\documentclass[acmlarge]{acmart}

\AtBeginDocument{%
  }

\usepackage{tabularx}
\usepackage{xcolor}

\setcopyright{cc}

\title{``What We See Are Just Data'': Interpretive Misalignment in Compulsory, High-Stakes Continuous Sensing}

\author{Yibo Meng}
\orcid{0009-0009-0370-5456}
\email{yim4007@med.cornell.edu}
\affiliation{%
  \institution{Cornell University}
  \city{Ithaca}
  \state{NY}
  \country{Ithaca, NY, USA}
}

\author{Shuai Ma}
\affiliation{
  \institution{Aalto University}
  \city{Helsinki}
  \country{Helsinki, Finland}}
\email{shuai.ma@aalto.fi}

\author{Bingyi Liu}
\orcid{0009-0000-4312-153X}
\affiliation{
  \institution{University of Michigan}
  \city{}
  \country{Ann Arbor, MI, United States}}
\email{bingyi@umich.edu}

\author{Chengxi Zang}
\affiliation{%
  \institution{Cornell University}
  \city{Ithaca}
  \state{NY}
  \country{Ithaca, NY, USA}
}
\email{chz4001@med.cornell.edu}

\author{Hongkai Chen}
\authornote{Corresponding author.}
\orcid{0000-0001-7206-6584}
\affiliation{
  \institution{The Chinese University of Hong Kong}
  \city{Hong Kong}
  \country{Hong Kong SAR, China}}
\email{hkchen@ie.cuhk.edu.hk}

\begin{document}

\begin{abstract}
Continuous sensing systems increasingly mediate high-stakes institutional decisions, yet how the resulting digital traces are interpreted across differently positioned stakeholders remains underexamined. 
While ubiquitous computing research traditionally prioritizes sensor precision, real-world reliability equally depends on how human actors translate ambiguous traces into consequential judgments. 
This study presents a dual-sided socio-technical analysis of electronic monitoring (EM) in China's community corrections system. 
Drawing on 38 semi-structured interviews with 26 monitored individuals and 12 supervising officers engaging with shared monitoring infrastructures (e.g., GPS ankle monitors, smart wristbands, and mobile check-in apps), we uncover a structural divergence in meaning-making that we term \textit{interpretive misalignment}. 
First, monitored individuals engage in \textit{backward reasoning}---retroactively inferring opaque system rules from sanction outcomes and actively probing spatial, temporal, and device boundaries under uncertainty. 
Second, supervising officers reconstruct behavior from fragmented traces via contextual heuristics and \textit{invisible interpretive tolerance}. 
Because officers' discretionary buffering remains uncommunicated through the interface, monitored individuals perceive the system as mechanically rigid, driving conservative over-compliance, strategic adaptation, disengagement, and evidentiary conflict. 
Synthesizing these dynamics, we propose a \textit{two-layer accuracy heuristic} that couples sensing accuracy with interpretive accuracy, and outline design directions for \textit{interpretive legibility} and \textit{bidirectional interpretability} that support uncertainty-aware displays, contextual evidence translation, and accountable institutional review.
\end{abstract}



\maketitle

\section{Introduction}

Electronic monitoring~(EM) systems utilize continuous sensing to track behavior and enforce institutional compliance, particularly within probation and parole contexts~\cite{yeh2010cost}.
More broadly, they exemplify ubiquitous computing systems that translate everyday activities into continuous data streams to support downstream context inference and decision-making~\cite{weiser1999computer,abowd2000charting}.
In these systems, an individual's physical locations, movements, and device states are abstracted into representations such as coordinates and alerts, forming the basis for consequential judgments~\cite{belur2020systematic}.
As continuous sensing expands into high-stakes domains, ranging from workplace monitoring~\cite{jarrahi2021algorithmic,lee2015working,park2021human,calacci2022bargaining,sum2025s} and gig-economy labor~\cite{meng2026data,zhang2023gig,liu2024algorithmic,rosenblat2016algorithmic,mohlmann2021algorithmic,ma2021advertiser,alkhatib2017examining} to healthcare~\cite{ma2023ensemble,veinot2018good,klasnja2015microrandomized,li2024emomarker} and public sector algorithms~\cite{brown2019toward,eubanks2017automating,saxena2021framework,cheng2019explaining}, the central challenge transcends mere data collection. 
Instead, the critical issue is how these digital traces are translated into consequential judgments that impact human lives~\cite{belur2020systematic}.
What is at stake is not only whether the sensing measurements are precise, but how these behavioral traces are interpreted and acted upon by different human stakeholders under conditions of inherent uncertainty~\cite{dourish2004we,lane2010survey,hightower2002location}. 

Existing research investigated related dimensions of sensing systems, including compliance and lived experiences in electronic monitoring~\cite{belur2020systematic,nellis2014understanding}, the context-dependence of sensed data in ubiquitous computing~\cite{hightower2002location,lane2010survey}, user sensemaking of opaque algorithms~\cite{rader2018explanations,kizilcec2016much}, and human-in-the-loop decision-making~\cite{dietvorst2015algorithm,bansal2021does}. 
However, these studies predominantly treat interpretation as an isolated, single-sided process, focusing either on user cognition or institutional discretion.
Consequently, less attention has been paid to how interpretation is jointly constructed across multiple actors associated with a shared sensing infrastructure, and how asymmetries in interpretive access systematically produce divergent understandings.
In practice, this interpretive process is rarely centralized; rather, it is distributed across differently positioned actors.
Monitored individuals in EM programs encounter the system primarily through its outcomes, forcing them to retroactively infer how their actions are recorded and evaluated.
Supervising officers, conversely, begin with system-generated traces and must reconstruct user behavior using contextual heuristics and institutional experience~\cite{belur2020systematic,weick1995sensemaking}. 
Because these two sides reason in opposing directions and operate with unequal access to context and interpretive mechanisms, the same underlying event and its data can systematically generate conflicting interpretations.

This structural limitation yields tangible consequences.
Sensing systems do not merely observe behavior; they actively structure how behavior becomes legible and actionable.
When interpretive processes are unevenly visible, uncertainty is not eliminated but rather redistributed, often falling disproportionately on those with the least access to how data are evaluated.
Consequently, monitored individuals must act not only under continuous observation but also under profound uncertainty regarding how their actions will be judged.
This condition provokes a spectrum of behavioral responses, including cautious self-restriction, strategic boundary probing, disengagement, and contestation~\cite{eslami2016first}.
As sensor-based monitoring becomes deeply embedded across societal domains, understanding how shared systemic data streams are interpreted across stakeholders is critical for designing systems that are socially robust, transparent, and accountable.

To systematically examine these issues, we investigate the following research questions: 
\begin{itemize}
    \item \textbf{RQ1:} How do monitored individuals and supervising officers construct interpretations of sensing data in EM systems, and how are these interpretations enacted in practice?

    \item \textbf{RQ2:} In what ways do these interpretations converge or diverge across actors, and what structural factors shape such differences?

    \item \textbf{RQ3:} How does interpretive (mis)alignment shape behavioral responses, decision-making practices, and interactions over time?
\end{itemize}

To answer these questions, we conducted a qualitative study drawing on 38 semi-structured interviews with 26 monitored individuals and 12 supervising officers within China's community corrections system.
Within this setting, sensing technologies, such as GPS ankle monitors and mobile reporting tools, track compliance with spatial, temporal, and behavioral constraints. 
Despite regional variations in legal and institutional frameworks, the core socio-technical properties of these systems, i.e., continuous data collection, remote interpretation, and asymmetric information access, remain broadly universal.
While our study does not analyze matched-pair reactions to isolated incidents, our dual-sided design investigates how these distinct groups interact with the same administrative, monitoring, and data systems. 
By capturing these interactional patterns, we derive qualitative insights into how interpretations are jointly constructed across actors.

Across our dual-sided analysis, we demonstrate that adverse behavioral outcomes in high-stakes continuous sensing stem not solely from imperfect sensors, but from how interpretive authority and contextual visibility are asymmetrically structured across actors. The main contributions of this paper are summarized as follows:
\begin{itemize}
    \item \textbf{Dual-Perspective Empirical Account of High-Stakes Continuous Sensing:} Based on 38 semi-structured interviews with 26 monitored individuals and 12 supervising officers in China's community corrections system, we provide a qualitative account of how both sides construct meaning around shared continuous sensing infrastructures in real-world, high-stakes settings.
    \item \textbf{Conceptualizing Interpretive Misalignment via Asymmetric Sensemaking and Invisible Interpretive Tolerance:} We characterize how monitored individuals engage in \emph{backward reasoning} (inferring system rules from opaque outcomes and boundary probing) while supervising officers engage in \emph{heuristic reconstruction} (inferring behavior from fragmented traces). 
    Crucially, we show how \emph{invisible interpretive tolerance}, where officers' context-sensitive buffering remains hidden from monitored individuals, paradoxically amplifies perceived system rigidity.
    \item \textbf{The Two-Layer Accuracy Heuristic}: Moving beyond traditional Ubicomp evaluations that equate system reliability with sensor precision, we introduce a two-layer accuracy framework that couples \emph{Layer 1 (sensing accuracy)} with \emph{Layer 2 (interpretive accuracy)}, showing how sensor noise and asymmetric contextual access interact to shape downstream judgments.
    \item \textbf{Design Directions for Bidirectional Interpretability:} We propose socio-technical design requirements centered on \emph{interpretive legibility} and \emph{bidirectional interpretability}, including sensor-uncertainty indicators, structured contextual evidence translation, and reviewer consistency tools, while critically examining institutional constraints and boundary-gaming risks.
\end{itemize}

\section{Related Work}

Our study lies at the intersection of continuous sensing, public sector algorithmic accountability, and the structural dynamics of human-AI interpretation.

\subsection{Electronic Monitoring as Compulsory, High-Stakes Continuous Sensing}

Electronic monitoring (EM) has traditionally been studied as a criminal justice technology for supervision, compliance, and alternatives to incarceration~\cite{malek2023legal,Richter2021}. 
Prior work has primarily examined its policy effectiveness, legal implications, and impact on recidivism~\cite{belur2020systematic}. 
Within this perspective, EM is treated as an institutional tool whose success is evaluated in terms of outcomes, rather than as an interactive system experienced in everyday life.

In parallel, UbiComp/IMWUT research has long examined systems that operate continuously to collect data and generate judgments beyond the moment of immediate user action~\cite{weiser1999computer,abowd2000charting}.
Such systems shape user behavior through feedback, reminders, and the psychological awareness of ongoing observation, as seen in domains ranging from personal informatics to workplace sensing~\cite{he2025myo,huang2019magtrack,choksi2024sensemo,rooksby2014personal,choe2014understanding,epstein2015lived,lupton2016quantified,sherman2014one,epstein2020,Consolvo2008}. 
EM shares many of these ubiquitous computing and HCI characteristics, but intensifies them in structurally important ways. Participation is compulsory, monitoring is prolonged, and the consequences of system interpretation can directly affect individuals' freedom and livelihoods~\cite{malek2023legal,Richter2021,belur2020systematic,hwang2026false}. 
As a result, human-computer interaction dynamics that remain subtle or optional in other tracking systems become unavoidable and highly consequential in EM. 
This makes EM a particularly revealing case for the UbiComp/IMWUT community to examine how high-stakes sensing systems are experienced and acted upon in practice.

\textbf{Positioning.} We treat EM not merely as a criminal justice technology, but as a dual-sided ubiquitous computing and HCI system. 
Unlike existing studies that focus on institutional outcomes or individual experience in isolation, we examine how different actors engage with shared systemic data streams and how these interpretations structurally relate to one another in practice.

\subsection{Algorithmic Opacity, Folk Theories, and User Sensemaking}

Across many sensing systems, users must navigate environments in which data collection and algorithmic judgment processes remain only partly visible. 
Data are continuously captured, processed remotely, and linked to consequences through mechanisms that are difficult to observe directly~\cite{Eiband2021,Kim2023,zhang2023gig}. 
Under such conditions, users cannot rely solely on explicit rules; they must actively construct working understandings of how the system operates.
Research on algorithmic opacity and folk theories demonstrates that people often develop informal mental models to explain system behavior, especially in algorithmically mediated domains such as social media and content moderation~\cite{ytre2021folk,bucher2017algorithmic,siles2020folk,eslami2016first,DeVito2017,Grill2022}. 
While AI explanations can sometimes help calibrate user trust and improve team performance, they often fail to achieve complementary performance if the user blindly relies on the algorithm~\cite{buccinca2021trust,bansal2021does}.
Furthermore, much of this work focuses on relatively low-stakes contexts, where misunderstanding may be inconvenient but rarely consequential.

In higher-stakes environments, the ubiquitous computing and HCI implications of such uncertainty become far more pronounced. 
When system judgments affect mobility, access, or sanctioning, inaccurate mental models can lead to psychological distress, unintended harms, or excessive caution~\cite{Pan2022,jhaver2018algorithmic,kang2024app}. 
Users may respond by actively probing system boundaries, experimenting with actions, and learning through feedback over time~\cite{Rieman1996,Kulesza2015}. 
Others rely on social learning, adjusting behavior based on observed consequences experienced by peers~\cite{Jhaver2024}. 
Prior ubiquitous computing and HCI work has similarly explored how users manage ambiguity and uncertainty in tracking systems through interactive and user-driven handling of imperfect sensor outputs~\cite{arakawa2023prism}. 
In this way, adaptation becomes an ongoing process of calibrating understanding under uncertainty.


\textbf{Positioning.} Prior work primarily examines sensemaking as a user-side process. In contrast, we study how such interpretations are formed alongside, and in relation to, institutional interpretation of shared systemic data streams, allowing us to examine how understanding is distributed across actors rather than confined to a single perspective.

\subsection{Street-Level Discretion and Human Judgment Over Ambiguous Traces}

In remote sensing systems, everyday activities are transformed into discrete data traces, such as coordinates, timestamps, and device signals. 
These traces capture only selected aspects of behavior while omitting crucial context, intention, and environmental conditions~\cite{Pavlov2026}. 
Consequently, interpretation becomes necessary: data do not directly reveal what happened, but must be translated into plausible accounts of human behavior.

Human-in-the-loop research has examined how people interact with algorithmic outputs, including when they accept, reject, or override recommendations~\cite{amershi2019guidelines,buccinca2021trust,wang2019human,passi2019problem,green2019disparate,Green2019,steyvers2024three}.
However, this work often assumes that systems produce meaningful, pre-interpreted outputs for human review~\cite{green2019disparate}.
In many sensing contexts, including EM, actors instead encounter raw or ambiguous traces whose significance is not self-evident~\cite{hwang2026false}. 
Recent human factors research shows that interpreting multimodal personal tracking data requires contextual sensemaking supported by human expertise and interactive interpretation processes~\cite{yang2026contextagent,li2025vital}.
In such settings, human judgment is not secondary but foundational.

Interpretation is further shaped by experience, heuristics, and institutional constraints. 
Research on street-level bureaucracy and public sector algorithms highlights how frontline actors---such as social workers or police officers—exercise discretion to bridge the gap between rigid policies and complex human realities~\cite{bovens2002street,lipsky1980street,chang2023street}. 
Yet this literature has paid less attention to how judgment operates when the evidence itself is technologically mediated and potentially ambiguous~\cite{Alkhatib2019}. 
Misinterpretation may therefore arise not only from misunderstanding human behavior, but also from misunderstanding the sensing system that produces the data.


\textbf{Positioning.} Existing ubiquitous computing and HCI work examines judgment either as human interaction with algorithmic outputs or as institutional street-level discretion. 
Our work connects these perspectives by demonstrating that while supervising officers frequently exercise street-level discretion to apply context-sensitive judgment, this flexibility remains entirely invisible to the monitored individuals. 
We propose \textit{invisible interpretive tolerance} to distinguish our framework from traditional street-level bureaucracy by highlighting how the {invisibility} of discretion shapes user behavior.

\subsection{Structural Asymmetry in Distributed Interpretation}

In many sensing systems, interpretation is not performed by a single actor but distributed across multiple roles. 
Data are generated in one context and interpreted in another, often by actors with different knowledge, goals, and access to information. 
As a result, shared systemic data streams may be understood differently depending on where and how interpretation takes place. 
This condition is particularly pronounced in EM. 
Monitored individuals act in the world and attempt to infer how their behavior is recorded and evaluated, whereas supervising officers begin from system-generated traces and reconstruct behavior from them. 
Although both sides engage with the shared sensing infrastructure, they do so from different starting points and with unequal access to contextual information and interpretive processes~\cite{Kaur2022}. 
Interpretation is therefore not shared but distributed, heavily influenced by adversarial power dynamics and the structural separation between action and data~\cite{d2020data,costanza2020design,barocas2016big,irani2019justice,velkova2021algorithmic}.

Sensemaking research suggests that people construct meaning through iterative cycles of action and interpretation~\cite{pirolli2005sensemaking,weick1995sensemaking}. 
However, this process depends on the availability of cues that can be observed and revised over time. 
In sensing systems such as EM, these cues are unevenly available. 
The transformation of behavior into data, and the opacity of how those data are interpreted, limit the ability of actors to align their understanding. 
As a result, divergence is not simply due to incomplete knowledge, but emerges from how interpretation itself is organized.
Prior work on algorithmic accountability and surveillance has shown that opacity can redistribute uncertainty, often placing greater interpretive burden on those with less access to system processes~\cite{ananny2018,manokha2018,Pan2022}.
Yet empirical accounts of how such asymmetries unfold across multiple actors engaging with the shared systemic data streams remain limited, particularly in high-stakes, continuously sensed environments.

\textbf{Positioning.} Building on this work, we introduce the concept of \textit{interpretive misalignment}. 
Rather than treating divergence as incidental, a purely cognitive misunderstanding, or a symptom of algorithmic opacity, we observe a structural outcome of how data, context, and interpretive access are asymmetrically distributed across actors.
\section{Methodology}

\begin{figure}[tb]
    \centering
    \includegraphics[width=\linewidth, trim=90pt 0pt 0pt 0pt, clip]{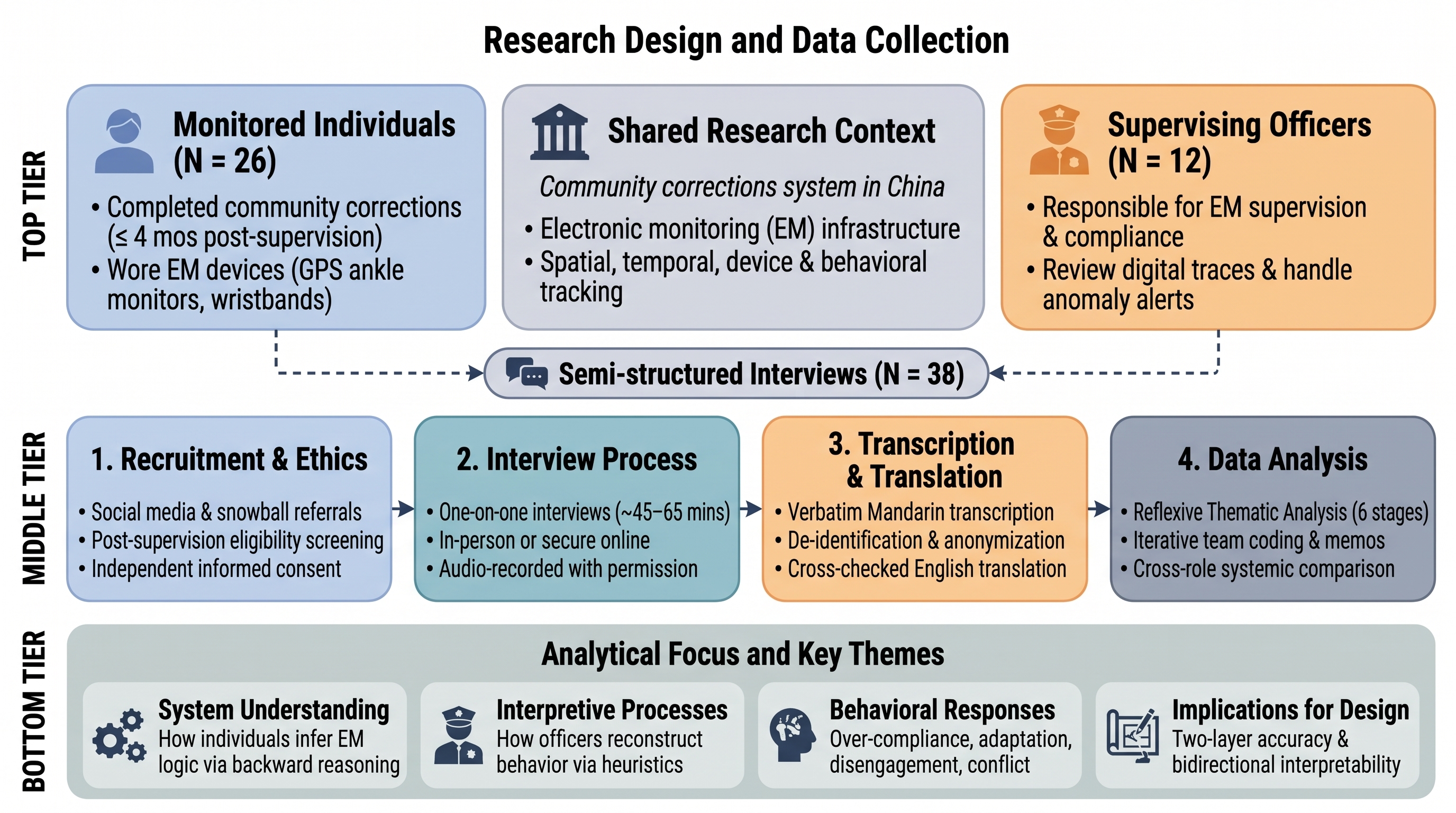}
    \caption{Overview of our dual-sided research design, recruitment safeguards, data collection, and reflexive thematic analysis process. 
    We conducted 38 semi-structured interviews with 26 monitored individuals and 12 supervising officers operating within China's community corrections system to examine systemic patterns of interpretive misalignment.}
    \Description{A three-tier diagram of the research design and data collection process. The top tier shows three panels converging into Semi-structured Interviews (N = 38): Monitored Individuals (N = 26, completed community corrections within 4 months post-supervision, wore EM devices), Shared Research Context (community corrections system in China, EM infrastructure, spatial, temporal, device, and behavioral tracking), and Supervising Officers (N = 12, responsible for EM supervision and compliance, review digital traces and handle anomaly alerts). The middle tier shows four sequential steps: (1) Recruitment and Ethics (social media and snowball referrals, post-supervision eligibility screening, independent informed consent), (2) Interview Process (one-on-one interviews lasting 45 to 65 minutes, in-person or secure online, audio-recorded with permission), (3) Transcription and Translation (verbatim Mandarin transcription, de-identification and anonymization, cross-checked English translation), and (4) Data Analysis (Reflexive Thematic Analysis in 6 stages, iterative team coding and memos, cross-role systemic comparison). The bottom tier shows four analytical focus areas: System Understanding, Interpretive Processes, Behavioral Responses, and Implications for Design.}
    \label{figure:study}
\end{figure}

This section outlines our qualitative methodology for investigating how monitored individuals and supervising officers engage with the same electronic monitoring infrastructure and administrative system. 
Figure~\ref{figure:study} details our dual-sided study design, participant recruitment, ethical safeguards, and the reflexive thematic analysis used to discover our findings.

\subsection{Research Design}
This study adopts a qualitative approach utilizing semi-structured interviews to investigate how monitored individuals and supervising officers in EM systems interpret data, and how such interpretations shape behavior and decision-making.
The study is organized around a central question: \emph{how are digital traces perceived, interpreted, and translated into action in real-world contexts?}

To capture this process across different roles, we include two participant groups, i.e., monitored individuals and supervising officers, representing the two primary sides of the system.
This dual-sided design enables us not only to examine individual experiences, but also to analyze how interpretations of the same administrative and monitoring infrastructure are constructed differently across actors.
Crucially, while our recruitment structure ensured that both groups operated within the same regional legal frameworks, technical platforms, and supervisory procedures (detailed in Section~\ref{sec:participants}), interviews were conducted independently under strict confidentiality safeguards. 
Consequently, our study focuses on uncovering systemic, role-based interpretive patterns and structural asymmetries rather than reconstructing or evaluating synchronous, matched-pair reactions to isolated historical incidents.

\subsection{Participant Recruitment and Demographics}\label{sec:participants}

We recruited participants from the two primary roles in EM systems: monitored individuals subject to monitoring constraints, and supervising officers responsible for interpreting monitoring data and making related decisions.
Participants were recruited through a combination of purposive and snowball sampling. 
Initial recruitment was conducted through social media to identify individuals with prior experience of EM, after which recruitment was expanded through participant referrals. 
Supervising officers entered the study through the referrals from supervised participants and had direct supervisory relationships with the corresponding individuals.
This matching structure ensured that the two groups had experience with the same administrative, monitoring, and data systems, enabling us to compare how the two sides described and interpreted shared systemic experiences.

To be eligible, monitored individuals were required to have at least three months of recent EM experience and to be able to describe concrete, first-hand accounts.
To reduce the potential risk of retaliation or undue influence from supervising officers, monitored individuals were only eligible if they had successfully completed their period of monitoring before entering the study. 
Furthermore, no more than four months could have elapsed since the end of their monitoring to minimize recall decay. 
Supervising officers were required to have direct practical experience utilizing monitoring data, such as reviewing anomalous records or making compliance decisions.

In total, 38 participants were included in the study, comprising 26 monitored individuals and 12 supervising officers.
One monitored individual declined to participate due to privacy concerns.
Most supervising officers were associated with one to three monitored individuals in our sample.
The sample was diverse in age, education, occupation, gender, and urban-rural background.
Most supervised participants wore GPS ankle monitors for location tracking and geofencing.
Some also used mobile phone-based systems for receiving reminders or interacting with the monitoring system, while a smaller number wore smart wristbands for behavioral logging.
In a few cases involving particularly intensive monitoring, additional sensors were deployed to monitor alcohol consumption or physiological indicators.
Detailed participant demographics are provided in the Appendix.

\subsection{Research Ethics}\label{sec:ethics}

This study received ethics approval from the authors' university. 
All participants were informed of the study purpose, interview procedures, data use, and potential risks and benefits. 
Participation was entirely voluntary; written informed consent was obtained prior to each interview, and participants could decline any question or withdraw at any time without consequence.

Given the institutional power asymmetries inherent in EM, we incorporated robust safeguards into recruitment and data collection.
We explicitly positioned the research team as independent academic investigators, emphasizing that participation was entirely detached from any supervisory, administrative, or legal process.
When monitored individuals referred supervising officers who had previously been involved in their supervision, participation remained independent and strictly confidential for both parties.
Neither party was informed whether the corresponding individual ultimately took part in the study, nor was any interview content disclosed across participants.

Because relationships between monitored individuals and supervising officers could themselves constitute sensitive and potentially identifying information, correspondence between participants was treated as highly confidential research data.
During analysis and reporting, identifying information was removed or generalized to prevent quotations, events, or contextual details from being used to reconstruct these relationships.
Participants received 50 RMB as compensation for their time, which was provided regardless of their decision to skip questions or terminate the interview early.


\subsection{Data Collection Procedures}

We utilized semi-structured interviews to develop an in-depth understanding of how participants experience, interpret, and act upon EM data.
Interview guides were iteratively developed based on our research questions and initial theoretical considerations.
All interviews were conducted one-on-one, either online or offline, lasting approximately 45 to 65 minutes. 
Interviews were conducted in Mandarin, audio-recorded with consent, transcribed verbatim, and translated into English for analysis by bilingual researchers, with translations cross-checked to ensure conceptual equivalence.

Interviews with monitored individuals focused on their everyday experiences under monitoring, their evolving understandings of how the system operates, and how such understandings shaped their behavior.
To navigate potential institutional pressure, the interview sequence moved from concrete daily experiences to abstract reflections.
Participants were first asked about the rules and constraints they followed in daily life and how these affected routines. 
The discussion then examined how they organized actions under these constraints, followed by their interpretations of system functioning (e.g., how location or time were recorded) and experiences of mismatch between behavior and system records. 
Finally, participants were asked how they responded to uncertainty, and how they perceived supervising officers’ interpretations, including whether disagreements occurred and how these influenced their views of the system. The full guide is provided in Table \ref{tab:interview_supervised} in the Appendix.

Interviews with supervising officers focused on how they interpret monitoring data and make decisions in practice. 
The interview began by reconstructing their routine workflow, including the types of data they encounter and how they use the system. 
We then examined how they interpret specific records or anomalies, what contextual information they incorporate, and how they infer behavior from data. 
Subsequent questions explored how they handle uncertainty in decision-making (e.g., when to observe, verify, or intervene) and how experience and familiarity with individuals shape judgment. 
In the later stages, supervising officers were asked about their perceptions of monitored individuals’ understanding of the system, experiences of disagreement, and reflections on system effectiveness and limitations. The full guide is provided in Table \ref{tab:interview_authorities} in the Appendix.

\subsection{Thematic Analysis with Constructed Narratives of Experience}
Operating from an interpretivist epistemological stance, we utilized Reflexive Thematic Analysis (RTA)~\cite{mcdonald2019reliability,muller2016machine,braun2006using,braun2019reflecting,braun2022thematic} to analyze the interview data.
Rather than treating participant accounts as objective ground truth, we analyzed them as \textbf{constructed narratives of experience}---focusing on how monitored individuals and supervising officers interpreted electronic monitoring data, and how these interpretations shaped their behavior and decision-making. 
The analysis was conducted jointly by three researchers, adhering to the RTA principles of recursiveness, interpretation, and researcher reflexivity.

The analysis proceeded through six iterative stages.
First, the three researchers repeatedly read all anonymized transcripts in full to build familiarity, recording initial impressions, potential patterns, and analytic memos relevant to the research questions.
Building on this, the researchers independently conducted open initial coding on shared portions of the text.
Coding was based on semantically meaningful units; while early coding stayed close to participants' original statements, researchers also noted more interpretive, latent meanings.
Coding discrepancies were not treated as errors to be eliminated, but were instead utilized as a basis for explicitly discussing different interpretive pathways, researcher positionality, and potential analytic assumptions.

In the second stage, the remaining transcripts were distributed across the three researchers for independent coding, with every transcript coded by a primary researcher and cross-examined by a secondary reviewer during regular analytic meetings. 
Rather than establishing a fixed, mechanistic codebook for inter-rater reliability calculation, which conflicts with the epistemological assumptions of RTA~\cite{braun2019reflecting,mcdonald2019reliability}, the team used coding comparisons to surface interpretive nuances, repeatedly merging, splitting, renaming, and reconceptualizing codes while documenting relationships among them. 
As the analysis progressed, the researchers transitioned from semantic codes toward higher-level patterns of meaning to form initial candidate themes, reaching thematic saturation by the 22nd monitored individual interview and the 10th supervising officer interview.

Third, the research team engaged in focused discussion and theme construction. 
The researchers reexamined whether the diverse codes within each candidate theme were organized around a shared central concept and assessed whether clear boundaries existed between different themes. 
During this process, candidate themes were iteratively merged, split, or discarded if they lacked sufficient explanatory power or evidentiary support. 
The team repeatedly returned to the full transcripts to ensure the candidate themes accounted for the relevant data as a whole, rather than relying solely on a few typical quotations.  

Fourth, we examined thematic patterns within the monitored individuals' cohort and the supervising officers' cohort separately, followed by a systematic cross-role comparison. Because our referral structure linked supervising officers with previously supervised participants from the same administrative jurisdictions, we were able to verify that both cohorts described identical technical hardware, mobile reporting interfaces, and local compliance rules. Maintaining strict interview independence and confidentiality (Section~\ref{sec:ethics}), we did not ask dyads to adjudicate each other's specific personal disputes; rather, we contrasted how each role understood system boundaries, attributed technical uncertainty, and assigned meaning to recurring operational anomalies. Across the dataset, we observed that while both groups broadly corroborated the technical realities of monitoring anomalies (e.g., indoor GPS drift, battery drain, or underground signal dropouts), their interpretive frameworks diverged systematically based on their opposing structural positions and informational access.


In the fifth stage, the researchers refined and named the final themes around clear central organizing concepts, explicitly specifying each theme's scope and boundaries.
To prevent overgeneralization, the team actively analyzed negative and disconfirming cases that deviated from dominant role patterns.
For example, while most monitored individuals responded to opaque tolerance with heightened anxiety and conservative over-compliance, a subset of lower-stakes participants (e.g., P2, P20) exhibited desensitization or delayed device charging, and while most supervising officers described applying contextual buffering to minor anomalies, officers handling high-risk categories (e.g., P34) or strict battery-power-off rules (e.g., P3's case) bypassed discretionary tolerance in favor of immediate intervention. 
Incorporating these boundary cases allowed us to theorize risk perception and institutional risk categorization as critical moderators of interpretive misalignment.

Finally, during the writing stage, the thematic analysis and the paper's overarching argument continued to develop iteratively. The researchers repeatedly returned to the original transcripts, analytic memos, and thematic structures to reexamine the correspondence between quotations and interpretations, adjusting thematic boundaries in response to new questions that arose during writing. The entire analytic process was treated as recursive rather than linear, with final results emerging through sustained engagement, comparison, and joint reflection among the research team.  
\section{Empirical Findings: Dual-Sided Sensemaking in Continuous Sensing}

\begin{figure}[tb]
    \centering
    \includegraphics[width=\linewidth]{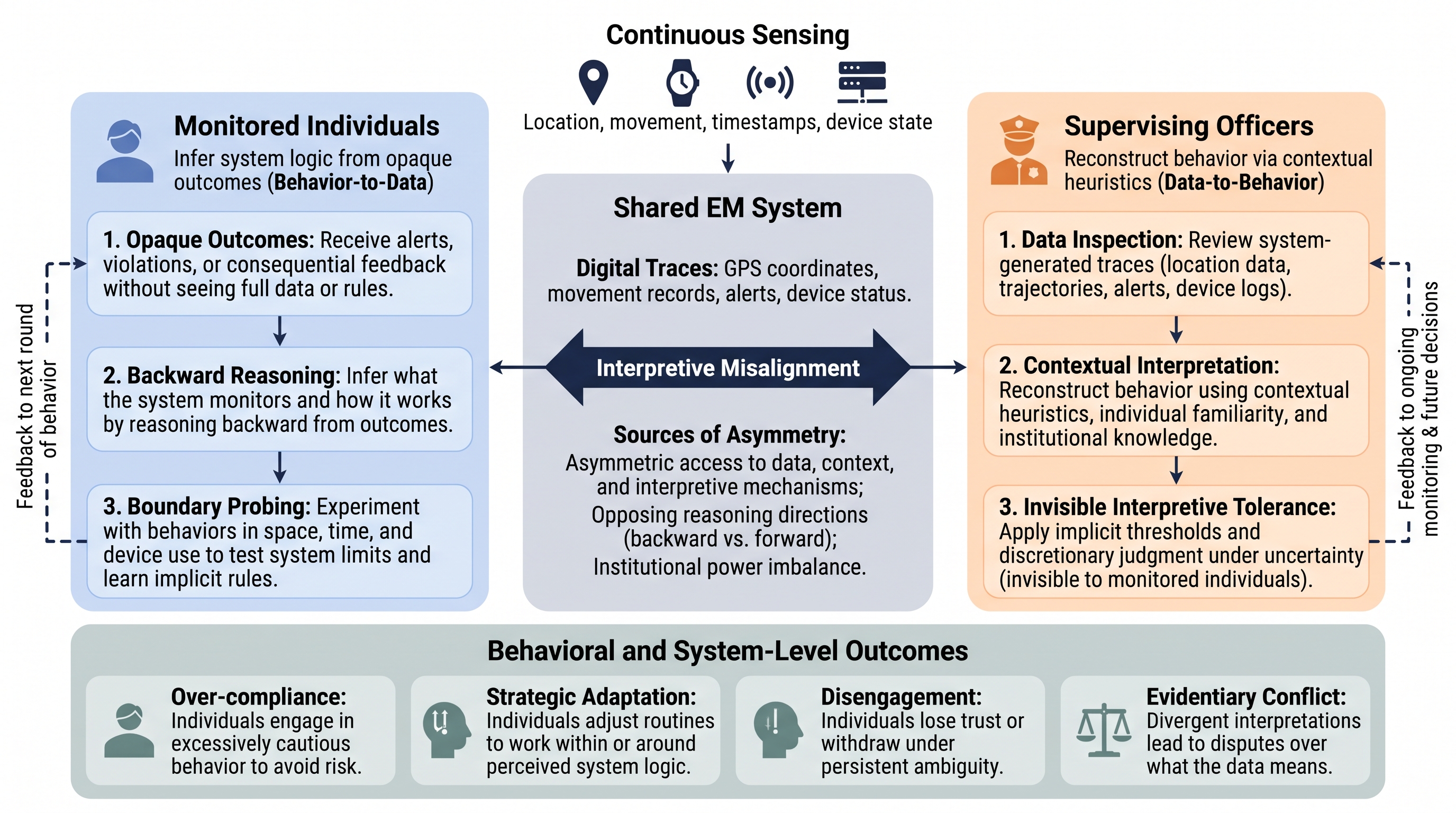}
    \caption{Conceptual and process model of interpretive misalignment in electronic monitoring (EM) systems. Monitored individuals and supervising officers engage with the same continuous sensing infrastructure from opposing inferential directions: monitored individuals reason backward from opaque outcomes to infer system logic and probe boundaries (left), whereas supervising officers reason from fragmented digital traces using contextual heuristics and invisible interpretive tolerance (right). Iterative feedback loops on both sides couple with structural asymmetries to generate over-compliance, strategic adaptation, disengagement, and evidentiary conflict over time.}
    \label{figure:process_model}
\end{figure}

Our findings are organized around three analytically distinct yet interrelated perspectives---monitored individuals, supervising officers, and their interactions via the same administrative, monitoring, and data systems.
This structure reflects the dual-sided nature of interpretation in EM systems while allowing us to address our research questions cohesively.
We first examine how monitored individuals and supervising officers construct and enact interpretations of sensing data (\textbf{RQ1}).
We then analyze how these interpretations diverge across actors, and how such divergence shapes behavioral responses, decision-making practices, and interactional dynamics over time (\textbf{RQ2}–\textbf{RQ3}).
As shown in Figure~\ref{figure:process_model}, our findings are synthesized into a process model of interpretive asymmetry that captures how monitored individuals and supervising officers construct interpretations and how misalignment emerges.

\subsection{Monitored Individuals: Backward Reasoning and Adaptation Under Multidimensional Constraints}

This section addresses \textbf{RQ1} by examining how monitored individuals construct interpretations of the monitoring system through everyday experience and how these interpretations guide their behavior.
For monitored individuals, daily life was not simply a matter of ``following rules''; rather, it was continuously structured by a monitoring apparatus comprising spatial, temporal, device-related, and behavioral constraints. 
We summarize these constraints into four categories: (1) \textit{spatial constraints}, requiring participants to remain within defined geographic boundaries or avoid prohibited areas; (2) \textit{temporal constraints}, such as curfews or designated presence requirements; (3) \textit{device-related constraints}, requiring participants to maintain the hardware (e.g., charging, ensuring signal stability, avoiding obstruction); (4) \textit{behavioral constraints}, such as prohibitions on contacting specific individuals, consuming alcohol, or drug use.
A small number of participants faced \textit{special constraints}, such as P21, who was required to wear vital-sign sensors to monitor health status and prevent suicidal tendencies.

These constraints varied in intensity depending on the assessed level of risk. 
For example, P1 noted, ``\textit{My restrictions were relatively light. The court only told me that I could not leave the Third Ring area of the city, plus a few small time-related restrictions. But it seems everyone is different. A friend of mine had much stricter restrictions. He told me that he was not allowed to go out after five in the afternoon.}''

Moreover, these constraints rarely operated in isolation; they compounded situationally.
A single trip or simple route choice had to satisfy multiple conditions simultaneously.
As P4 explained, ``\textit{Generally speaking, time and space restrictions are both there. I’ve also seen very light restrictions where only space is restricted, but more often many things are stacked together. For example, in my case, the police wouldn’t let me drink, smoke, or go out at night.}''

Crucially, the enforcement of these rules depended on a computational system that remained largely opaque to the users.
Although participants were informed of the formal rules, their understanding was often incomplete.
P11, for instance, did not know the precise geographic boundaries of the prohibited ``eastern district.'' 
More significantly, participants lacked visibility into how the system recorded location, calculated time, or flagged anomalous behavior. 
This combination of explicit rules and opaque computation meant that monitored individuals could not reliably organize their behavior based on the rules alone. Instead, they had to continuously infer how the system operated in practice to adjust their actions.

\subsubsection{Inferring System Logic from Opaque Outcomes via Backward Reasoning}

Under sustained restriction, participants gradually developed informal models of how the system functioned.
Rather than relying on official explanations, which were often absent, participants engaged in \textit{backward reasoning}, inferring the system's perceptual scope and decision logic retrospectively based on everyday experiences, anomalous records, and peer information.
This feedback-driven sensemaking process was typically triggered by enforcement uncertainty: when participants encountered discrepancies between their own physical actions and the system's records, their prior rule-based understanding could no longer account for the outcomes, prompting them to construct new interpretive frameworks. 
Drift in spatial boundaries, ambiguity in time judgments, and unpredictability in device behavior transformed the wearable system itself into an object requiring continuous interpretation.

For instance, multiple participants experienced situations where they had not crossed a physical boundary but were recorded as having done so.
P21 recalled, ``\textit{I wasn’t allowed to leave my home. But the ankle bracelet’s detection was completely inaccurate. I was just walking around right by the doorway, clearly still inside, but later when I checked the record, it looked like I had gone outside a bit. At that point I had no idea how it was calculating. Luckily the police didn’t come after me at the time. Later my friend told me that, strictly according to the law, even crossing the boundary by that little bit could be grounds to prosecute me. I was extremely worried.}''

Similar uncertainty emerged surrounding temporal constraints. 
Participants understood that they were required to return at specific times, yet did not know how the system handled borderline cases. 
P16 explained, ``\textit{Some time ago I was required to be home before eight. At first I thought getting to the door by eight, or entering the house, would count. Later I unfortunately realized that the system’s accurate positioning—meaning the location point it used to judge that I was at home—seemed to be somewhere near my bedroom. So at the beginning, very unfortunately, I was already home at 7:58, but I hadn’t gone back to the bedroom yet. Because of that, I was required to write an extra self-criticism.}''

Participants were also unable to assess the system’s sensitivity to device anomalies. 
P3 noted, ``\textit{This really troubled me a lot. I really wanted to tell the police about my forgetfulness. Sometimes the battery was almost dead, and I forgot to charge it, so it powered off automatically, and then I was taken back to prison and locked up for ten days. I still feel speechless thinking about it.}''

For behavioral restrictions, inferring the system's logic proved even more difficult.
P17 stated, ``\textit{I don’t understand how this system is monitoring me, but I strongly suspect that it calculates the places where the other person (the participant’s former victim) often appears on the map, such as his home or workplace. Last month I was absolutely certain that I had never gone to see that person, but one afternoon the police still came to me and asked whether I had met him. They interrogated me for a very, very long time and almost went out to check surveillance footage.}''

Through these repeated experiences, participants backward-engineered operational understandings---recognizing that boundaries had margins of error, temporal rules allowed some buffer, or certain behaviors triggered alerts more easily.
While imprecise, these models rendered the system sufficiently predictable to guide action.
As P22 explained, ``\textit{After using it for a long time, you start to feel that it’s not a dead line. Some places are fuzzy, so you have to leave yourself some room. Otherwise the system may trap you by the way it judges things.}''

\subsubsection{Calibrating Mental Models through Active Boundary Probing}

Once participants formed an initial understanding, they generally did not rely on it blindly. Instead, they engaged in active behavioral testing to calibrate their interpretative models. 
This manifested as an action-based model-testing process, where individuals introduced small deviations under relatively low-risk conditions to observe the system's reactions. 
Triggered by the absence of clear system feedback, this \textit{probing behavior} emerged across spatial, temporal, and device-related dimensions.  

At spatial boundaries, probing often involved deliberate observation. 
P25 described, ``\textit{That time I just stood right at the edge and didn’t move, watching whether the point on the system would drift outside. Sometimes it would float a bit and then come back. I stood there watching for a while. I needed to know its drift range, you know. To make sure I definitely didn’t cross the boundary, the space I can actually stay in is the range designated by the police minus the system’s monitoring drift range.}'' 
A more active form involved slight crossing, as P1 noted, ``\textit{I would step out just a tiny bit and then come back right away, just to see whether it would record it. If you don’t test it yourself, you can’t figure out how it calculates.}''

Under temporal constraints, participants adjusted timing to test tolerance.
P7 explained, ``\textit{I tried using some less important time restrictions to test how this wristband calculates things. I tried clicking a few minutes earlier or later...and I found that it still didn’t deduct points.}''
Probing also extended to device usage; P19 noted, ``\textit{One day I did absolutely nothing. I very simply charged the ankle bracelet to full and then just waited for the battery to run out completely. I needed to know its battery life,}'' while P20 added, ``\textit{Sometimes when the battery is running low, I won’t charge it immediately.}''

Participants further relied on indirect observation and incremental testing.
P9 explained, ``\textit{you watch whether other people do them...and gradually understand,}'' while P22 described inferring sensing mechanisms based on situational experiences. P15 stated, ``\textit{You test it bit by bit---first see whether it reacts, then gradually increase it.}''
Through this iterative probing, participants gradually transformed highly uncertain interpretations into stable experiential rules.

\subsubsection{Risk-Modulated Routines: Strategic Adaptation vs.\ Conservative Compliance}

As monitored individuals developed more stable understandings, their behavior transitioned from exploratory probing to structured action.
At this stage, the system became embedded in everyday decision-making. 
Modulated by risk perception, participants generally adopted one of two behavioral orientations: \textit{strategic adaptation} or \textit{conservative compliance}.

When risks were perceived as manageable, participants favored strategic adaptation, exploiting system flexibility to optimize their daily routines.
P2 described that ``\textit{I drew a very clear boundary area on the map and set an alert on my phone,}'' while P11 recognized that ``\textit{Meal logging actually records daily frequency rather than time. I still check in twice for meals every night.}''

Conversely, when perceived consequences were severe, participants adopted conservative compliance, artificially expanding safety margins to minimize risk.
P4 noted, ``\textit{I'd rather take a detour. I feel like I shrink inward,}'' while P12 explained, ``\textit{I usually go back much earlier. I would immediately take a photo.}''
In behavioral decisions,
P8 described establishing stable routines for device management, whereas P12 emphasized maintaining consistently safe device conditions. 
P23 described selective engagement based on perceived detectability, and P21 emphasized complete avoidance, noting that ``\textit{I won't test those boundary-related things.}''

These orientations are not fixed personality types, but dynamic strategies for coping with systemic uncertainty. Risk perception dictated whether participants sought to strategically exploit system flexibility or tightly constrain themselves, illustrating an ongoing, interactive relationship between the user and the monitoring infrastructure.  

\subsection{Supervising Officers: Heuristic Reconstruction and Discretion Under Incomplete Traces}

This section addresses \textbf{RQ1} from the perspective of supervising officers, examining how they interpret behavioral traces and make decisions under conditions of incomplete and ambiguous data.

Unlike monitored individuals who act directly within physical environments, supervising officers operate primarily through a data interface generated by the same administrative and monitoring systems.
The system presents them with compressed behavioral traces---coordinates, trajectory paths, battery statuses, and automated anomaly alerts.
These traces appear as discrete events (e.g., ``19:03 location deviation,'' ``20:01 failed to arrive on time,'' or ``23:12 signal interruption'') rather than fully contextualized actions.
Consequently, supervising officers do not encounter ``what someone did,'' but rather ``what the system shows.'' 
Their core task lies in translating these fragmented traces into a plausible interpretive account of behavior.
For example, a single ``boundary crossing'' might reflect GPS drift or an actual violation; 
a ``signal interruption'' might result from environmental interference or a deliberate evasion attempt. 
Under such conditions, judgment is rarely a binary calculation but an ongoing inferential process.

\subsubsection{Contextualizing Fragmented Traces Beyond Isolated Data Points}

In routine work, supervising officers consistently noted that they rarely interpret data as isolated points. 
Through accumulated experience, they develop \textit{operational models} mapping data patterns to plausible behaviors.
Because system records do not perfectly map to real-world actions, individual data points lack explanatory sufficiency and must be contextualized.

This is particularly evident with spatial data.
P27 explained, ``\textit{What we see and what they see are both just data---location data… But we have to infer and judge their behavior based on these data. We have to equate certain data with certain behaviors—for example, if the location stays outside the boundary for a long time, then it will be judged as noncompliance with spatial restrictions.}'' Similarly, P29 noted that ``\textit{The court requires that they not leave the urban area. The boundary is actually described very vaguely. In practice, I do not regard it as a boundary crossing as long as the offender has not gone more than one kilometer beyond the boundary I drew.}''

Regarding temporal and device-related data, officers frequently rely on trajectory continuity.
P29 recalled, ``\textit{Once the system showed that he got home at 8:03, but he had actually already started heading back. The last few minutes he was just lingering downstairs. We let it go.}'' 
P30 explained that ``\textit{the signal was lost in an underground parking garage. That’s basically a signal blind spot}'' and did not warrant intervention.
Similarly, for behavioral restrictions, P31 noted that ``\textit{their trajectories were very similar, sometimes even overlapped. But we have to look at where the overlap occurs, if they overlap at a wet market, we generally don’t think that is a problem.}''
Through environmental knowledge and accumulated experience, officers actively reorganize fragmented traces into actionable judgments.

\subsubsection{Relational Familiarity and Heuristic-Driven Behavioral Inference}

These interpretive models are continuously refined based on the supervising officers' evolving familiarity with specific individuals.
Driven by workload and time constraints, which make line-by-line analysis impractical, supervising officers rely heavily on \textit{heuristic-driven inferences}. 
Notably, monitored individuals are largely unaware of this \textit{relational continuity}.

Familiarity shapes how anomalies are interpreted.
P32 recalled, ``\textit{there was one person about ten minutes late every time. later I found out that he had a problem with his left leg, so as long as he started heading back, it was fine.}'' 
P33 noted that ``\textit{one person stopping at the same intersection for three consecutive days, I would pay special attention.}''
Contextual knowledge can also support lenient interpretations; P35 described: ``\textit{this young man slept during the day and worked at night...we considered a reversed routine to be compliant.}''

Frequency and duration serve as critical heuristic indicators.
P30 explained that being ``\textit{a little bit late''} for ``\textit{several consecutive days}'' suggested ``\textit{an attitude problem,}'' 
while P36 suspected ``\textit{manual manipulation}'' if a device ``\textit{went offline four or five times in a single day.}''
For behavioral restrictions, supervising officers often infer relationships through trajectory patterns.
P27 stated, ``\textit{trajectories overlapped three times and each overlap lasted more than twenty minutes. We can basically judge that they had contact.}''
These heuristics are not formalized policies but practical patterns of judgment that allow supervising officers to efficiently process high volumes of uncertain data.  
%

\subsubsection{Risk-Stratified Triage: Delayed Judgment, Observation, and Verification}

After interpreting the data, supervising officers must decide how to intervene.
This process balances the risks of over-intervention against under-detection, leading officers to frequently employ \textit{delayed judgment}, \textit{continued observation}, and \textit{external verification}.

For minor spatial or temporal anomalies, supervising officers often prioritize observation over immediate action. 
P30 noted, ``\textit{His trajectory briefly crossed the boundary, (but) we didn’t handle it immediately. We watched over the next few days.}''
Similarly, temporal anomalies are often interpreted in relation to broader behavioral patterns. 
P32 noted, ``\textit{if it’s just 8:01 or 8:02, we won’t intervene right away. But if it happens several days in a row, then we step in.}''

Verification is typically the first step for device anomalies, with P27 explaining, ``\textit{there was a signal interruption. I first called to confirm instead of immediately deciding that it was a violation.}''
In behavioral cases, decisions are often even more cautious and rely on multiple sources of evidence. 
P29 described, ``\textit{two people stayed in a shopping mall, we would not directly decide. We also look at trajectories.}''

Risk orientation heavily dictates these strategies.
For high-risk individuals, P34 noted that ``\textit{even a very small anomaly will make us act earlier.}'' 
In lower-risk cases, supervising officers tend to delay judgment, as P37 stated: ``\textit{If the evidence is insufficient, we observe first. We won’t draw conclusions lightly.}''
Ultimately, supervising officers' decisions are not straightforward mechanical executions of predefined rules, but contextual, risk-based judgments applied under uncertainty.

\subsection{Interpretive Misalignment: Behavioral and Interactional Consequences of Dual-Sided Reasoning}

This section brings the two perspectives into a shared analytic framework (addressing \textbf{RQ2} and \textbf{RQ3}) to examine how interpretations converge or diverge, and how such (mis)alignment shapes subsequent behavior and interactions.
The preceding sections illustrate how monitored individuals infer system behavior based on physical experience, while supervising officers infer human behavior based on digital traces. These two forms of understanding operate simultaneously around the same administrative, monitoring, and data systems, yet frequently diverge in practice.  


\subsubsection{Opposing Inferential Directions: Behavior-to-Data vs.\ Data-to-Behavior}

Interpretive divergence in EM systems arises from a fundamental asymmetry in how actors engage with the same administrative, monitoring, and data systems. 
Monitored individuals begin from their own actions and attempt to infer how the system records them (\textit{behavior-to-data}); supervising officers begin from system-generated traces and work backward to reconstruct the behavior (\textit{data-to-behavior}).
The core issue is not whether one side is objectively ``correct,'' but that their interpretations are constructed under fundamentally unequal conditions regarding access to data, context, and the mechanisms of reasoning. 
Supervising officers utilize experience and contextual knowledge to tolerate uncertainty, while monitored individuals operate with strictly limited visibility into the system's logic.


\subsubsection{Invisible Interpretive Tolerance and the Paradox of Perceived Rigidity}
\label{subsec:invisibleinterpretivetolerance}
A critical feature of this asymmetry is that the supervising officers' interpretive flexibility remains entirely hidden from the monitored individuals.
This \textit{invisible interpretive tolerance} means that while officers may ignore minor deviations or contextualize GPS drift, the system interface communicates none of this nuance.
As foundational research notes, infrastructure typically remains invisible until it breaks down or surfaces anomalies~\cite{star1999ethnography,bowker2015boundary}.
In this context, the monitoring apparatus only becomes visible to the monitored individuals through opaque alerts, rigid boundaries, or unexplained records. Because they experience the technological constraints but never the human flexibility that buffers them, monitored individuals are forced to assume the strictest possible enforcement of formal rules, perceiving the system as an invisible, highly rigid mechanism.

P23 illustrated this pressure: ``\textit{I have no idea how they look at it, so I just treat it as if I can’t make a single mistake. As soon as I get close to the boundary I feel there’s risk. To be honest, sometimes that puts a lot of pressure on me. I end up obsessing over things that are actually meaningless, like whether I’m walking within three meters of the roadside.}''

Conversely, supervising officers maintain significant buffering room.
P35 explained, ``\textit{For things like crossing the boundary by a few meters for one or two minutes, we generally won’t deal with it right away. We first look at whether similar cases appear again over the next few days.}''
Because this tolerance is not fed back to the user, individuals construct highly conservative models.
P1 lamented, ``\textit{We have our own inferred parts, and I already mentioned that earlier. In some small matters, in lower-risk areas, we really do have our own fuzzy system of data understanding. But if you look at the system as a whole, I think our understanding is still very lacking. You know, for many behaviors considered relatively dangerous, I simply do not dare to experiment.}''

Therefore, monitored individuals also adopted a conservative scope of action.
P10 stated, ``\textit{we don’t know the clear rules---or at least I don’t know the clear concepts that the authorities are using. And since my own offense was treated very seriously, many small actions make me feel that they are very important and very serious. That creates a huge amount of psychological pressure for me.}'' 
P16 noted, ``\textit{sometimes I really want to have a meeting with the police. Or just put a camera on me directly and forget about privacy so they can see exactly what I’m doing all the time. Mainly because right now, using these data to infer my behavior really makes me feel enormous pressure. It feels even more stressful than being watched 24 hours a day.}''

\textbf{Triangulating Self-Reported Discretion with Monitored Individuals' Accounts.} Because supervising officers' accounts of flexible judgment could reflect occupational self-presentation—portraying their enforcement practices as reasonable and humane—we triangulated these claims against monitored individuals' independent narratives. Monitored individuals' accounts indirectly corroborated the existence of uncommunicated tolerance thresholds: participants frequently described instances where minor spatial drift (e.g., P21's doorway drift, P25's boundary float), brief temporal delays (e.g., P7's check-in testing), or fuzzy boundaries (e.g., P22) did not trigger immediate sanctions. Crucially, however, because monitored individuals could not distinguish whether the absence of punishment resulted from sensor blindness, delayed officer review, or deliberate human leniency, this uncommunicated flexibility failed to reassure them—functioning instead as unpredictable ambiguity.

\subsubsection{Downstream Consequences: Over-Compliance, Disengagement, and Evidentiary Conflict}

These structural disparities yield profound behavioral outcomes.
Most monitored individuals adopt hyper-cautious strategies, treating systemic uncertainty itself as a primary risk factor.
For others, persistent opacity produces psychological stress, resignation, and disengagement.
P2, for instance, stated, ``\textit{I don’t really care anymore. My offense was relatively minor. Being overtime doesn’t lead to much punishment anyway---it just means I have to wear the ankle bracelet a few more days. Fine, whatever, whenever. At this point I don’t care about time restrictions at all.}''

In extreme cases, interpretive misalignment breeds explicit cognitive conflict and distrust.
One participant (unnumbered to protect confidentiality) expressed, ``\textit{When you can’t clearly determine where the exact judgment rule lies, interpretive space is held by those in power, and then they can impose unlimited pressure on the supervised person. Have you heard that old saying? Unclear laws can create the greatest possible deterrent effect. That’s why I think they use data inference like this.}'' (This quotation reflects the participant’s perspective and does not represent the authors’ view.)
When enforcement standards vary or technical artifacts mimic violations, the two sides fundamentally disagree on what constitutes valid evidence.
P20 recalled, ``\textit{I told them directly that I had not gone out at all, that their data were wrong, but they still said the record showed otherwise. I was really angry. I wanted to sue the enforcement officer for deliberately targeting me.}'' From the officers' perspective, however, the data remained the primary arbiter of truth, as P38 noted:~``\textit{Sometimes some people insist that they did nothing wrong, but we can only judge based on the system records and the overall trajectory.}''


Taken together, interpretive misalignment is not a singular flaw but a structural generator of multiple pathways:~\textit{over-compliance} driven by hidden flexibility, \textit{disengagement} under persistent ambiguity, and overt resistance emerging from \textit{evidentiary conflict}. 
These pathways clearly illustrate how, within the exact same administrative, monitoring, and data systems, the asymmetric interpretation of those systems reshapes human behavior.  

\subsection{Situating Findings within China's Community Corrections Context}\label{sebsec:chinacontext}
Consistent with socio-technical analyses of regionally situated computing infrastructures, several empirical patterns in our data are shaped by the specific legal and administrative environment of community corrections in China. 
For instance, the severity of certain sanction outcomes---such as administrative detention for a powered-off ankle monitor (P3) or mandatory written self-criticisms for minor spatial-temporal deviations (P16)---reflects local statutory enforcement mechanisms and administrative governance norms. 
Similarly, the vagueness of certain court-mandated spatial boundaries (e.g., prohibiting departure from an unspecified ``urban area'' or ``eastern district,'' as noted by P11 and P29), which required frontline officers to manually draw geofences and establish informal one-kilometer buffers, reflects local judicial-administrative handoffs that may be more standardized in other jurisdictions. 
These institutional features likely amplify monitored individuals' risk perceptions and intensify their reliance on conservative compliance.

At the same time, the core socio-technical mechanisms identified in our analysis, namely, \emph{asymmetric sensemaking} across opposing inferential directions (\emph{behavior-to-data} vs.\ \emph{data-to-behavior}) and \emph{invisible interpretive tolerance}, stem from structural properties of remote continuous sensing architectures that transcend any single national context. 
Physical sensor limitations such as urban GPS multipath drift, indoor signal attenuation, and battery decay are inherent to mobile and wearable tracking hardware globally~\cite{hightower2002location,hwang2026false}. 
Likewise, the structural separation between the physical environment where data are generated and the remote administrative interface where traces are triaged is a defining feature of dual-sided monitoring systems worldwide~\cite{belur2020systematic,nellis2014understanding,Richter2021}. 
While cross-national comparative fieldwork is needed to test how varying legal appeal rights alter these dynamics, our findings isolate how asymmetric interface visibility transforms technical ambiguity into unevenly distributed psychological and evidentiary burdens.
\section{Discussion}

In this section, we discuss the implications of our qualitative observations. 
We explore how continuous sensing in compulsory, high-stakes environments structurally generates interpretive misalignment. 
We then introduce a conceptual model of two-layer accuracy, detail the mechanisms of asymmetric sensemaking, and provide design implications aimed specifically at resolving structural misalignment between system actors.  

\subsection{Compulsory Continuous Sensing as an Extreme Revealing Case for Ubicomp}

EM is commonly understood as a criminal justice technology for enforcing compliance and enabling alternatives to incarceration~\cite{belur2020systematic,Richter2021,malek2023legal}.
However, our qualitative observations suggest that it also serves as a revealing case of continuous sensing, making visible dynamics that are often less observable in everyday ubiquitous computing systems.

At a structural level, EM shares key properties with many continuous sensing systems.
Data are collected persistently, interpreted at a distance, and translated into judgments that shape behavior through anticipated consequences rather than direct instruction~\cite{weiser1999computer,manokha2018}. 
What distinguishes this setting is the combination of compulsory participation, limited ability to disengage, and consequential outcomes. These conditions amplify processes that are often intermittent or reversible in other domains, allowing them to be observed more clearly.

Participants continuously adapted behavior under ongoing sensing and anticipated consequences. Many developed stable routines, maintained conservative safety margins, or selectively adjusted activities in response to perceived system boundaries.
While similar forms of behavioral adaptation have been observed in domains such as personal informatics and voluntary tracking~\cite{epstein2020,Consolvo2008}, in those contexts, adaptation is often optional, temporary, and easier to exit.
In EM, these dynamics become sustained, consequential, and deeply embedded within an institutional power structure.


\subsection{The Two-Layer Accuracy Heuristic: Coupling Sensing and Interpretation}

Mobile sensing research has often prioritized improving detection accuracy and intervention timing as primary means of supporting behavior change~\cite{Lin2012,Froehlich2009,wang2022personalized}. 
A central concern has been how to accurately detect user states and intervene at appropriate moments~\cite{nahum2016just}. 
Our findings suggest that this perspective remains incomplete because it treats sensing accuracy as the sole source of system reliability, overlooking the subsequent layer of human interpretation through which sensed data are translated into judgments.
\begin{figure}[tb]
  \centering
  \includegraphics[width=\textwidth, trim=90pt 0pt 0pt 0pt, clip]{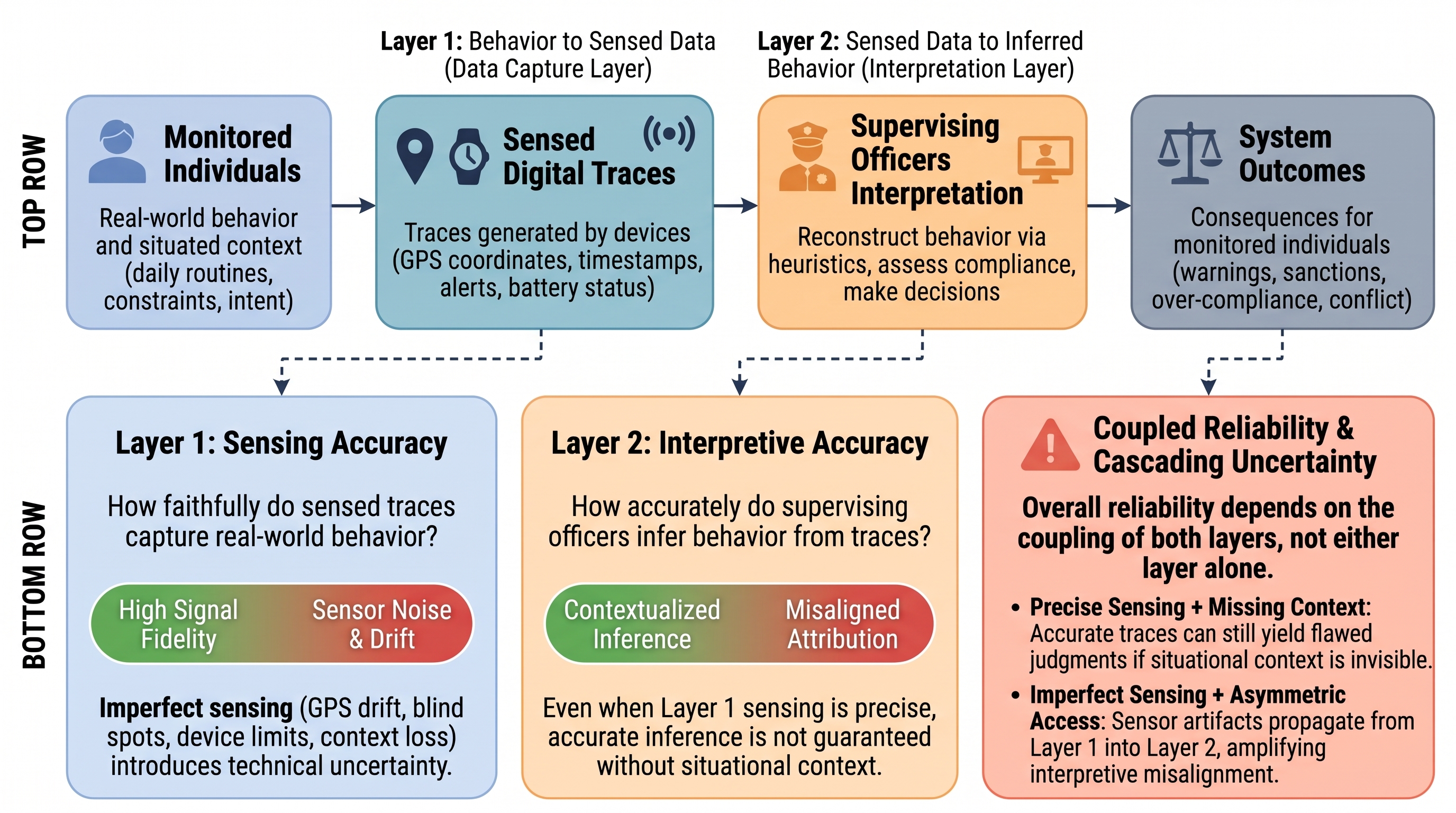}
  \caption{Conceptual model of the two-layer accuracy heuristic in continuous sensing systems. Rather than a mathematical formula, this heuristic illustrates how overall socio-technical reliability depends on the coupling of Layer 1 (sensing accuracy) and Layer 2 (interpretive accuracy). Even when Layer 1 traces are technically precise, omitted situational context in Layer 2 can yield misaligned attribution; when Layer 1 introduces technical artifacts (e.g., GPS drift or signal loss), uncertainty propagates into Layer 2 and amplifies evidentiary conflict.}
  \Description{A two-row conceptual diagram illustrating the two-layer accuracy heuristic. The top row shows four boxes from left to right: Monitored Individuals (real-world behavior and situated context), Layer 1: Behavior to Sensed Data (Sensed Digital Traces), Layer 2: Sensed Data to Inferred Behavior (Supervising Officers' Interpretation), and System Outcomes. The bottom row shows three linked analytical cards under Layer 1, Layer 2, and System Outcomes: Layer 1 Sensing Accuracy (contrasting High Signal Fidelity with Sensor Noise and Drift), Layer 2 Interpretive Accuracy (contrasting Contextualized Inference with Misaligned Attribution), and Coupled Reliability and Cascading Uncertainty (highlighting the risks of Precise Sensing + Missing Context and Imperfect Sensing + Asymmetric Access).}
  \label{fig:two-layer}
\end{figure}
In EM, the transformation from behavior to decision unfolds through two coupled layers.
We conceptualize this as a \textit{two-layer accuracy heuristic}, as shown in Figure~\ref{fig:two-layer}.
The first layer concerns \textit{sensing accuracy}: how faithfully sensed data capture real-world behavior. 
The second layer concerns \textit{interpretive accuracy}: how accurately supervising officers infer behavior and make decisions based on those data traces.
Even if sensing at the first layer were perfectly accurate, the second layer does not guarantee correct inference, since interpretation depends on context, assumptions, and discretionary reasoning not fully specified by the data. 
When sensing is imperfect, uncertainty introduced at the first layer further propagates into the second layer, amplifying ambiguity and the potential for misinterpretation.

This layered conceptual structure shifts attention from sensing accuracy alone to the broader sociotechnical problem of how data become actionable judgments.
Sensing extends beyond data collection into the interpretive processes through which traces are contextualized, evaluated, and acted upon.
Because actors differ substantially in their access to data, contextual information, and interpretive authority, systematic asymmetries emerge in how the same traces are understood.
As a result, overall system reliability depends not only on whether the sensors are accurate, but also on how interpretation is organized across actors and institutions.



\subsection{Theorizing Interpretive Misalignment: Asymmetric Sensemaking and Invisible Tolerance}

\subsubsection{Opposing Inferential Directions and Invisible Discretion}
Both monitored individuals and supervising officers engaged with the same administrative, monitoring, and data systems, but from fundamentally different inferential directions.
Monitored individuals began with their own actions and attempted to infer how the system would register and evaluate them, whereas supervising officers began with system-generated traces and worked backward to reconstruct behavior. Because interpretive access was asymmetrically distributed, the system organized understanding through unequal visibility into judgment processes. We describe this interactional pattern as \textit{asymmetric sensemaking}.

This asymmetry extended beyond inferential directionality. Many monitored individuals perceived the system as rigid and low-tolerance because they could not see how judgments were made. Supervising officers, however, often described flexible and context-sensitive practices in which minor deviations could be ignored or contextualized. This discretion remained largely hidden from monitored individuals. We refer to this hidden flexibility as \textit{invisible interpretive tolerance}.  
This opacity was further reinforced when many monitored individuals were unaware that judgments were often made by relatively stable supervising officers who accumulated contextual knowledge over time. 
As a result, even decisions involving situated human judgment appeared impersonal and mechanically rigid to the monitored individuals.  


Therefore, invisible interpretive tolerance leads many monitored individuals to overestimate system rigidity, shaping behaviors such as conservative compliance, strategic adaptation, disengagement, and conflict.
For some participants, uncertainty itself was interpreted as a mechanism of institutional control~\cite{manokha2018,murray2024chilling}. 
These dynamics were also unevenly distributed, as supervising officers sometimes described lower tolerance thresholds and earlier intervention for individuals categorized as higher risk~\cite{hwang2026false}.
Because these dynamics arise from how systems structurally organize interpretation rather than from individual misunderstanding, the burden cannot rest solely on users learning hidden rules. Instead, attention must shift toward how systems and institutions make discretion and accountability visible.

\subsubsection{Distinguishing Interpretive Misalignment from Existing Frameworks.} While our findings engage with established literature on algorithmic opacity, street-level bureaucracy, and sensor uncertainty, \emph{interpretive misalignment} and \emph{invisible interpretive tolerance} capture a distinct socio-technical mechanism along three dimensions:
\begin{enumerate}
    \item \textbf{Beyond Single-Sided Algorithmic Folk Theories}: Prior work on algorithmic opacity and folk theories~\cite{DeVito2017,Grill2022,bucher2017algorithmic,eslami2016first} primarily examines how end users construct mental models of deterministic, automated black-box algorithms in low-stakes environments. 
    In contrast, \textit{interpretive misalignment} characterizes a \textit{dual-sided, human-mediated coupling}:~monitored individuals attempt to reverse-engineer what they assume is a rigid computational rule, unaware that the outcomes they observe are filtered through fluctuating human heuristics on the institutional side.
    \item \textbf{Beyond Co-Present Street-Level Discretion}: Classic street-level bureaucracy~\cite{lipsky1980street} and street-level algorithm theory~\cite{Alkhatib2019} examine how frontline workers exercise discretion during direct encounters, where clients can often observe, negotiate, or benefit from an officer's leniency. 
    In continuous remote sensing, however, discretion operates silently behind a data interface.
    Our concept of \textit{invisible interpretive tolerance} demonstrates that when frontline leniency (e.g., ignoring a 1 km boundary buffer or a brief curfew delay) is structurally hidden by the interface, human flexibility fails to buffer user anxiety---paradoxically producing the behavioral effects of rigid panoptic control (over-compliance, boundary probing, and psychological stress).
    \item \textbf{Beyond Single-Layer Sensor Uncertainty}: Traditional ubiquitous computing research treats location drift or signal loss as hardware/algorithmic noise to be minimized or visualized for a single user~\cite{chen2022rfcam,arakawa2023prism,dourish2004we,hightower2002location}. 
    Our \textit{two-layer accuracy heuristic} demonstrates that in adversarial or asymmetric monitoring, Layer 1 sensor uncertainty propagates into Layer 2 human inference, where unequal access to environmental context transforms technical artifacts into evidentiary disputes.
\end{enumerate}


\subsection{Mitigating Misalignment: Design Implications for Dual-Sided Systems}

\subsubsection{Design Principle and Core Requirement: Interpretive Legibility via Bidirectional Interpretability}
If uncertainty and interpretive misalignment are structurally produced rather than incidental, design must deliberately support both those being judged and those doing the judging.
Our qualitative observations suggest that uncertainty about how data are interpreted can be more burdensome than the observation itself.
Some participants explicitly stated they would prefer direct observation over inferential monitoring because it reduces ambiguity about what is being seen and how it will be evaluated. 
This points to a critical shift in design focus: beyond making sensing visible, systems must make judgment legible to resolve structural misalignment.

\noindent{\textbf{Design Principle: Interpretive Legibility}.}
Across both sides, the central design principle is {interpretive legibility}: systems should make not only what was sensed, but how it was interpreted, visible and contestable.
While related ideas appear in explainable AI and algorithmic accountability research~\cite{liao2020questioning,hirsch2017designing,kaur2020interpreting,ananny2018}, our findings suggest a stronger requirement: legibility must be co-designed across actors who occupy different positions in the interpretive process. Designing for only one side does not resolve interpretive misalignment---it merely redistributes it.

\noindent{\textbf{Core Requirement: Bidirectional Interpretability}.}
To achieve interpretive legibility and reduce misalignment in dual-sided systems, we identify bidirectional interpretability as a key requirement. Existing design efforts often focus on making systems interpretable to end users or supporting decision-making for institutional actors, but rarely address how interpretability should be coordinated across both sides simultaneously. Reducing misalignment requires systems to support mutual visibility: enabling monitored individuals to understand how their data are interpreted, while also allowing supervising officers to access contextualized accounts of behavior beyond raw traces. Rather than attempting to eliminate uncertainty entirely, design should make interpretation negotiable and shared across actors.

\subsubsection{Concrete Design Directions for Dual-Sided Sensing Systems}
Building on this principle to explicitly target interpretive misalignment, we derive the following concrete design implications:  

\begin{itemize}
    \item \textbf{Make uncertainty visible rather than implicit.} For monitored individuals, a central challenge is that technical artifacts of sensing, such as GPS drift and signal interruption, can produce records indistinguishable from intentional violations at the data interface~\cite{hwang2026false}. 
    Current systems often flatten this distinction, presenting all traces as equally authoritative. Instead, systems should expose uncertainty as a first-class feature. This includes attaching confidence indicators to location records, annotating known signal blind spots, and providing time-windowed summaries that distinguish momentary boundary excursions from sustained departures.
    Formal temporal monitoring frameworks capable of quantifying cumulative duration over time windows~\cite{chen2025cumulative} could help operationalize such summaries, filtering transient GPS drift from sustained compliance violations.
    
    \item \textbf{Support evidence translation, not just data display}.
    Beyond presenting data, systems should enable users to actively participate in interpretation. Useful mechanisms include contextual evidence submission (e.g., timestamped photos, calendar records, third-party confirmations) and trace-to-decision explanations that clarify how specific data points contribute to judgments~\cite{Cobbe2021, Zhang2020},
    utilizing intuitive presentations~\cite{guo2024vivar} or textual feedback to reduce opacity.
    Participants' informal practices, such as photographing their location upon returning home, indicate a strong unmet demand for such support. Without it, users are forced into costly behavioral strategies like risky probing or excessive self-restriction.

    \item \textbf{Design contestation as an interpretive process, not a post hoc appeal}.
    Contestation should not begin only after sanctions occur. 
    In several cases, disputes arose not from a lack of appeal channels, but from incompatible evidentiary frameworks: system records on one side and lived experience on the other. 
    Effective contestation therefore requires mechanisms that translate between forms of evidence~\cite{venkatasubramanian2020philosophical,karimi2021algorithmic}, allowing users to understand how records are interpreted and to contribute alternative contextual accounts in a form that supervising officers can meaningfully evaluate.

    \item \textbf{Support interpretive work for institutional reviewers}.
    For supervising officers, the challenge is complementary.
    Supervising officers worked with fragmented traces under time pressure and without systematic support for distinguishing technical artifacts from behavioral signals. Systems should therefore surface uncertainty to support human judgment rather than replace it. This includes automated detection of GPS drift patterns using environmental context, anomaly triage tools that prioritize cases requiring human attention, consistency dashboards that reveal variation across reviewers~\cite{steyvers2024three}, and auditable intervention logs that make discretionary decisions reviewable~\cite{Green2019, lipsky1980street}. 
    These features make human judgment more informed, consistent, and accountable, ultimately reducing the gap of interpretive misalignment.
\end{itemize}

\subsubsection{Institutional Constraints, Deterrence Incentives, and Boundary-Gaming Risks} Mirroring socio-technical analyses of accountability infrastructures, our design directions represent empirically grounded requirements rather than frictionless technical fixes, and face two structural tensions in correctional settings. 
First, regarding \emph{mechanism-level} gameability, fully exposing supervising officers' exact discretionary thresholds (e.g., revealing that an officer ignores excursions under one kilometer or delays under three minutes) would invite strategic boundary gaming, effectively shifting the compliance boundary outward. 
Therefore, bidirectional interpretability should \textbf{not} expose raw enforcement thresholds; instead, it should expose \textbf{Layer 1 sensor-state feedback} (e.g., indicating when GPS confidence is degraded indoors or in urban canyons so compliant users know the system recognizes signal drift) alongside \textbf{structured channels for Layer 2 context annotation} (e.g., allowing users to attach verified environmental tags to anomalous traces). 
Second, regarding \emph{institutional incentives}, correctional agencies may intentionally preserve ambiguity as a behavioral deterrent---a dynamic explicitly suspected by our participants (Section 4.3.3). 
Even where institutions resist granting full contestability to monitored individuals, however, reducing false-positive conflicts and standardizing officer triage remains institutionally valuable for alleviating officer workload and preventing escalated evidentiary disputes.

\section{Limitations, Transferability, and Future Work}

This study has several methodological and contextual limitations that bound the interpretation of our findings and point to directions for future ubiquitous computing research. 
First, our analysis relies on retrospective semi-structured interviews, which are well-suited for surfacing internal sensemaking processes, informal mental models, and perceived uncertainties that system logs cannot capture, but are inherently subject to recall bias and self-presentation effects. 
Crucially, supervising officers' accounts of flexible, context-sensitive judgment and ``interpretive tolerance'' must be understood as situated professional narratives rather than directly audited behavioral logs; in interviews, frontline authorities may naturally emphasize their reasonableness and leniency while underreporting rigid or arbitrary enforcement. 
While we mitigated this risk by triangulating officers' accounts against monitored individuals' independent descriptions of unpunished spatial drift and temporal buffers (Section~\ref{subsec:invisibleinterpretivetolerance}), future research should combine qualitative inquiry with anonymized institutional log audits or ethnographic shadowing of officer triage workflows.

Second, given the acute power asymmetries of criminal justice supervision, participant recruitment and self-reporting require careful qualification. 
To protect monitored individuals from institutional retaliation and minimize fear of adversarial consequences, we recruited through independent social media channels and restricted eligibility to individuals who had already completed their supervision period (within four months post-completion). 
However, our reliance on participant-initiated snowball referrals to recruit supervising officers introduces potential selection bias: monitored individuals who were willing to refer their former supervising officers (and officers willing to participate) likely represent comparatively functional supervisory relationships, potentially underrepresenting cases involving severe adversarial breakdown, revocation, or re-incarceration. 
Furthermore, even post-supervision, lingering caution regarding legal authorities may have led some participants to soften accounts of intentional boundary violations or evasion.

Third, while our dual-sided recruitment ensured that monitored individuals and supervising officers operated within shared regional administrative and technical infrastructures, ethical and confidentiality safeguards precluded us from observing matched officer--individual dyads jointly adjudicating the exact same anomaly record in real time. 
Consequently, our findings establish systemic, role-based divergence in interpretive frameworks rather than synchronous, event-level discrepancies across matched pairs. 
Future work in lower-risk or consenting environments could employ in-situ event-contingent diary studies or dyadic walkthrough protocols to trace how both sides interpret identical sensor traces at the exact moment an alert is triggered.

Fourth, our empirical findings are situated within China's community corrections system, where compulsory participation, high sanction stakes, and local administrative norms (Section~\ref{sebsec:chinacontext}) amplify both user anxiety and the deterrent effect of system opacity. While the structural properties of dual-sided continuous sensing—persistent data collection, remote inference, and asymmetric visibility—appear across domains such as workplace surveillance, gig-economy dispatching, insurance telematics, and remote patient monitoring, the lived experience of \textit{invisible interpretive tolerance} will vary across accountability structures. In voluntary or commercial settings where users retain the agency to exit or negotiate, uncommunicated human flexibility may be experienced as benign leeway rather than coercive ambiguity.
For example, prior dual-sided work on real-time tracking in food delivery platforms~\cite{meng2026data} shows that customers translate spatial-temporal anomalies into moralized judgments of courier negligence, prompting couriers to manage their visible ``data shadow.'' 
Whereas platform tracking exposes workers to rigid, user-facing metric judgment, compulsory EM couples high legal stakes with invisible institutional discretion, producing a distinct form of anxiety driven by uncommunicated human buffering.

Finally, although we engage with foundational HCI and sociological frameworks such as sensemaking~\cite{weick1995sensemaking} and street-level bureaucracy~\cite{lipsky1980street}, these theories were largely formulated in Western administrative contexts. Cross-cultural comparative studies are needed to examine how differing statutory due-process guarantees, algorithmic transparency mandates, and institutional cultures reshape the distribution of interpretive authority across ubiquitous sensing systems globally.
\section{Conclusion}
This study examined electronic monitoring as a form of continuous sensing in which the same administrative, monitoring, and data systems give rise to systematically divergent interpretations. Monitored individuals inferred system behavior from opaque outcomes, while supervising officers interpreted digital traces through contextualized judgment that remained largely invisible to the users. This asymmetry did not simply reflect a difference in perspective; it systematically shaped behavior, producing intensified self-regulation, resignation, and, in some cases, explicit conflict over what counts as valid evidence.  
Our findings point to a broader implication for the UbiComp/IMWUT community: sensing systems do not govern through data collection alone, but through how interpretation is distributed. Data traces do not carry meaning by themselves; rather, they must be translated into actionable judgments. When this interpretive process remains unevenly visible, uncertainty is not eliminated but redistributed, often concentrating on those with the least access to how decisions are made.  
As sensing technologies increasingly structure mobility, work, health, and everyday life, improving detection accuracy alone is insufficient. What is needed is a fundamental shift in design toward making interpretation legible, contestable, and accountable across all actors. Addressing interpretive misalignment is therefore not merely a matter of usability, but a foundational requirement for building more equitable and trustworthy sensing systems.  

\begin{acks}
We thank all participants for sharing their experiences and insights.
\end{acks}

\section*{Ethics Statement and AI Usage}
This study was reviewed and approved by the institutional ethics review board of the authors' university.
All participants provided written informed consent prior to participation, and strict anonymization and confidentiality protocols were maintained throughout data collection, analysis, and reporting.
Generative AI tools were used solely for language polishing and copy-editing of author-written text; all empirical data collection, thematic coding, and conceptual development were conducted entirely by the authors.

\bibliographystyle{ACM-Reference-Format}
\bibliography{references}

@article{dourish2004we,
  title={What we talk about when we talk about context},
  author={Dourish, Paul},
  journal={Personal and ubiquitous computing},
  volume={8},
  number={1},
  pages={19--30},
  year={2004},
  publisher={Springer}
}

@article{velkova2021algorithmic,
  title={Algorithmic resistance: Media practices and the politics of repair},
  author={Velkova, Julia and Kaun, Anne},
  journal={Information, Communication \& Society},
  volume={24},
  number={4},
  pages={523--540},
  year={2021},
  publisher={Taylor \& Francis}
}

@inproceedings{eslami2016first,
  title={First I "like" it, then I hide it: Folk Theories of Social Feeds},
  author={Eslami, Motahhare and Karahalios, Karrie and Sandvig, Christian and Vaccaro, Kristen and Rickman, Aimee and Hamilton, Kevin and Kirlik, Alex},
  booktitle={Proceedings of the 2016 cHI conference on human factors in computing systems},
  pages={2371--2382},
  year={2016}
}

@inproceedings{li2024emomarker,
  title={EmoMarker: A privacy-preserving, multi-modal sensing system for dyadic digital biomarkers of expressed emotions for patients with dementia},
  author={Li, Yang and Yu, Doris Sau Fung and Chen, Shuangzhou and Xing, Guoliang and Chen, Hongkai},
  booktitle={Proceedings of the 22nd Annual International Conference on Mobile Systems, Applications and Services},
  pages={614--615},
  year={2024}
}

@inproceedings{brown2019toward,
  title={Toward algorithmic accountability in public services: A qualitative study of affected community perspectives on algorithmic decision-making in child welfare services},
  author={Brown, Anna and Chouldechova, Alexandra and Putnam-Hornstein, Emily and Tobin, Andrew and Vaithianathan, Rhema},
  booktitle={Proceedings of the 2019 CHI conference on human factors in computing systems},
  pages={1--12},
  year={2019}
}

@article{zhang2023gig,
  title={Gig worker’s perceived algorithmic management, stress appraisal, and destructive deviant behavior},
  author={Zhang, Linzi and Yang, Jie and Zhang, Yiming and Xu, Guohu},
  journal={Plos one},
  volume={18},
  number={11},
  pages={e0294074},
  year={2023},
  publisher={Public Library of Science San Francisco, CA USA}
}

@article{liu2024algorithmic,
  title={How algorithmic management influences gig workers’ job crafting},
  author={Liu, Rong and Yin, Haorong},
  journal={Behavioral Sciences},
  volume={14},
  number={10},
  pages={952},
  year={2024},
  publisher={MDPI}
}

@inproceedings{lee2015working,
  title={Working with machines: The impact of algorithmic and data-driven management on human workers},
  author={Lee, Min Kyung and Kusbit, Daniel and Metsky, Evan and Dabbish, Laura},
  booktitle={Proceedings of the 33rd annual ACM conference on human factors in computing systems},
  pages={1603--1612},
  year={2015}
}

@article{chen2025cumulative,
  title={Cumulative-time signal temporal logic},
  author={Chen, Hongkai and Zhang, Zeyu and Roy, Shouvik and Bartocci, Ezio and Smolka, Scott A and Stoller, Scott and Lin, Shan},
  journal={ACM Transactions on Embedded Computing Systems},
  volume={24},
  number={5s},
  pages={1--23},
  year={2025},
  publisher={ACM, New York, NY}
}

@article{yang2026contextagent,
  title={Contextagent: Context-aware proactive llm agents with open-world sensory perceptions},
  author={Yang, Bufang and Xu, Lilin and Zeng, Liekang and Liu, Kaiwei and Jiang, Siyang and Lu, Wenrui and Chen, Hongkai and Jiang, Xiaofan and Xing, Guoliang and Yan, Zhenyu},
  journal={Advances in Neural Information Processing Systems},
  volume={38},
  pages={167509--167543},
  year={2026}
}

@article{chen2022rfcam,
  title={Rfcam: Uncertainty-aware fusion of camera and wi-fi for real-time human identification with mobile devices},
  author={Chen, Hongkai and Munir, Sirajum and Lin, Shan},
  journal={Proceedings of the ACM on Interactive, Mobile, Wearable and Ubiquitous Technologies},
  volume={6},
  number={2},
  pages={1--29},
  year={2022},
  publisher={ACM, New York, NY, USA}
}

@article{meng2026data,
  title={When Data Becomes Judgment: Misaligned Interpretations and Accountability in Food Delivery Platforms},
  author={Meng, Yibo and Shi, Shuoning and Liu, Bingyi and Chen, Hongkai},
  journal={arXiv preprint arXiv:2609.39311},
  year={2026}
}

@article{sum2025s,
  title={``It's Always a Losing Game'': How Workers Understand and Resist Surveillance Technologies on the Job},
  author={Sum, Cella M and Shi, Caroline and Fox, Sarah E},
  journal={Proceedings of the ACM on Human-Computer Interaction},
  volume={9},
  number={2},
  pages={1--32},
  year={2025},
  publisher={ACM New York, NY, USA}
}

@article{calacci2022bargaining,
  title={Bargaining with the black-box: Designing and deploying worker-centric tools to audit algorithmic management},
  author={Calacci, Dan and Pentland, Alex},
  journal={Proceedings of the ACM on Human-Computer Interaction},
  volume={6},
  number={CSCW2},
  pages={1--24},
  year={2022},
  publisher={ACM New York, NY, USA}
}

@inproceedings{park2021human,
  title={Human-AI interaction in human resource management: Understanding why employees resist algorithmic evaluation at workplaces and how to mitigate burdens},
  author={Park, Hyanghee and Ahn, Daehwan and Hosanagar, Kartik and Lee, Joonhwan},
  booktitle={Proceedings of the 2021 CHI conference on human factors in computing systems},
  pages={1--15},
  year={2021}
}

@article{yeh2010cost,
  title={Cost-benefit analysis of reducing crime through electronic monitoring of parolees and probationers},
  author={Yeh, Stuart S},
  journal={Journal of Criminal Justice},
  volume={38},
  number={5},
  pages={1090--1096},
  year={2010},
  publisher={Elsevier}
}

@article{malek2023legal,
  title={Legal and human rights issues in the use of electronic monitoring 
         (using {GPS} `tracking' technology) in forensic mental health 
         settings in the {UK}},
  author={Malek, S and Hearn, D and Fahy, T and Tully, J and Exworthy, T},
  journal={Medicine, Science and the Law},
  volume={63},
  number={4},
  pages={309--315},
  year={2023},
  publisher={SAGE Publications},
  doi={10.1177/00258024231174820}
}

@article{Richter2021,
  author  = {Richter, Marina and Ryser, Beat and Hostettler, Ueli},
  title   = {Punitiveness of electronic monitoring: Perception and experience of an alternative sanction},
  journal = {European Journal of Probation},
  volume  = {13},
  number  = {3},
  pages   = {262--281},
  year    = {2021},
  doi     = {10.1177/20662203211046284}
}

@article{Epstein2020,
author = {Epstein, Daniel A. and Caldeira, Clara and Figueiredo, Mayara Costa and Lu, Xi and Silva, Lucas M. and Williams, Lucretia and Lee, Jong Ho and Li, Qingyang and Ahuja, Simran and Chen, Qiuer and Dowlatyari, Payam and Hilby, Craig and Sultana, Sazeda and Eikey, Elizabeth V. and Chen, Yunan},
title = {Mapping and Taking Stock of the Personal Informatics Literature},
year = {2020},
issue_date = {December 2020},
publisher = {Association for Computing Machinery},
address = {New York, NY, USA},
volume = {4},
number = {4},
url = {https://doi.org/10.1145/3432231},
doi = {10.1145/3432231},
journal = {Proc. ACM Interact. Mob. Wearable Ubiquitous Technol.},
month = dec,
articleno = {126},
numpages = {38}
}

@inproceedings{Consolvo2008,
author = {Consolvo, Sunny and McDonald, David W. and Toscos, Tammy and Chen, Mike Y. and Froehlich, Jon and Harrison, Beverly and Klasnja, Predrag and LaMarca, Anthony and LeGrand, Louis and Libby, Ryan and Smith, Ian and Landay, James A.},
title = {Activity sensing in the wild: a field trial of ubifit garden},
year = {2008},
isbn = {9781605580111},
publisher = {Association for Computing Machinery},
address = {New York, NY, USA},
url = {https://doi.org/10.1145/1357054.1357335},
doi = {10.1145/1357054.1357335},
booktitle = {Proceedings of the SIGCHI Conference on Human Factors in Computing Systems},
pages = {1797–1806},
numpages = {10},
location = {Florence, Italy},
series = {CHI '08}
}

@article{hwang2026false,
  title={False Alerts Related to {GPS} Electronic Monitoring in 
         {Illinois Cook County Sheriff's Office}},
  author={Hwang, S and Maniar, P C and Smith, J and Nivens, K},
  journal={Criminal Justice Review},
  volume={0},
  number={0},
  year={2026},
  publisher={SAGE Publications},
  doi={10.1177/07340168251329096}
}

@inproceedings{DeVito2017,
author = {DeVito, Michael Ann and Gergle, Darren and Birnholtz, Jeremy},
title = {"Algorithms ruin everything": RIPTwitter, Folk Theories, and Resistance to Algorithmic Change in Social Media},
year = {2017},
isbn = {9781450346559},
publisher = {Association for Computing Machinery},
address = {New York, NY, USA},
url = {https://doi.org/10.1145/3025453.3025659},
doi = {10.1145/3025453.3025659},
booktitle = {Proceedings of the 2017 CHI Conference on Human Factors in Computing Systems},
pages = {3163–3174},
numpages = {12},
location = {Denver, Colorado, USA},
series = {CHI '17}
}

@article{Rieman1996,
author = {Rieman, John},
title = {A field study of exploratory learning strategies},
year = {1996},
issue_date = {Sept. 1996},
publisher = {Association for Computing Machinery},
address = {New York, NY, USA},
volume = {3},
number = {3},
issn = {1073-0516},
url = {https://doi.org/10.1145/234526.234527},
doi = {10.1145/234526.234527},
journal = {ACM Trans. Comput.-Hum. Interact.},
month = sep,
pages = {189–218},
numpages = {30}
}

@inproceedings{Kulesza2015,
author = {Kulesza, Todd and Burnett, Margaret and Wong, Weng-Keen and Stumpf, Simone},
title = {Principles of Explanatory Debugging to Personalize Interactive Machine Learning},
year = {2015},
isbn = {9781450333061},
publisher = {Association for Computing Machinery},
address = {New York, NY, USA},
url = {https://doi.org/10.1145/2678025.2701399},
doi = {10.1145/2678025.2701399},
booktitle = {Proceedings of the 20th International Conference on Intelligent User Interfaces},
pages = {126–137},
numpages = {12},
location = {Atlanta, Georgia, USA},
series = {IUI '15}
}

@inproceedings{Eiband2021,
author = {Eiband, Malin and Buschek, Daniel and Hussmann, Heinrich},
title = {How to Support Users in Understanding Intelligent Systems? Structuring the Discussion},
year = {2021},
isbn = {9781450380171},
publisher = {Association for Computing Machinery},
address = {New York, NY, USA},
url = {https://doi.org/10.1145/3397481.3450694},
doi = {10.1145/3397481.3450694},
booktitle = {Proceedings of the 26th International Conference on Intelligent User Interfaces},
pages = {120–132},
numpages = {13},
location = {College Station, TX, USA},
series = {IUI '21}
}

@inproceedings{Kim2023,
author = {Kim, Sunnie S. Y. and Watkins, Elizabeth Anne and Russakovsky, Olga and Fong, Ruth and Monroy-Hern\'{a}ndez, Andr\'{e}s},
title = {"Help Me Help the AI": Understanding How Explainability Can Support Human-AI Interaction},
year = {2023},
isbn = {9781450394215},
publisher = {Association for Computing Machinery},
address = {New York, NY, USA},
url = {https://doi.org/10.1145/3544548.3581001},
doi = {10.1145/3544548.3581001},
booktitle = {Proceedings of the 2023 CHI Conference on Human Factors in Computing Systems},
articleno = {250},
numpages = {17},
location = {Hamburg, Germany},
series = {CHI '23}
}

@article{manokha2018,
  title={Surveillance, Panopticism, and Self-Discipline in the Digital Age},
  author={Manokha, Ivan},
  journal={Surveillance \& Society},
  volume={16},
  number={2},
  pages={216--230},
  year={2018},
  doi={10.24908/ss.v16i2.8346}
}

@article{murray2024chilling,
  title={The Chilling Effects of Surveillance and Human Rights: 
         Insights from Qualitative Research in {Uganda} and {Zimbabwe}},
  author={Murray, Daragh and Fussey, Pete and Hove, Kuda and 
          Wakabi, Wairagala and Kimumwe, Paul and Saki, Otto and 
          Stevens, Amy},
  journal={Journal of Human Rights Practice},
  volume={16},
  number={1},
  pages={397--412},
  year={2024},
  doi={10.1093/jhuman/huad020}
}

@inproceedings{green2019disparate,
  title={Disparate interactions: An algorithm-in-the-loop analysis of fairness in risk assessments},
  author={Green, Ben and Chen, Yiling},
  booktitle={Proceedings of the conference on fairness, accountability, and transparency},
  pages={90--99},
  year={2019}
}

@article{Green2019,
author = {Green, Ben and Chen, Yiling},
title = {The Principles and Limits of Algorithm-in-the-Loop Decision Making},
year = {2019},
issue_date = {November 2019},
publisher = {Association for Computing Machinery},
address = {New York, NY, USA},
volume = {3},
number = {CSCW},
url = {https://doi.org/10.1145/3359152},
doi = {10.1145/3359152},
journal = {Proc. ACM Hum.-Comput. Interact.},
month = nov,
articleno = {50},
numpages = {24}
}

@article{steyvers2024three,
  title={Three Challenges for {AI}-Assisted Decision-Making},
  author={Steyvers, Mark and Kumar, Aakriti},
  journal={Perspectives on Psychological Science},
  volume={19},
  number={5},
  pages={722--734},
  year={2024},
  doi={10.1177/17456916231201465}
}

@article{chang2023street,
  title={Street-Level Bureaucracy in Public Administration: 
         A Systematic Literature Review},
  author={Chang, A and Brewer, Gene A},
  journal={Public Management Review},
  volume={25},
  number={11},
  pages={2191--2211},
  year={2023},
  doi={10.1080/14719037.2022.2065517}
}

@book{lipsky1980street,
  title={Street-Level Bureaucracy: Dilemmas of the Individual 
         in Public Services},
  author={Lipsky, Michael},
  year={1980},
  publisher={Russell Sage Foundation},
  address={New York},
  url={http://www.jstor.org/stable/10.7758/9781610447713}
}

@inproceedings{Alkhatib2019,
author = {Alkhatib, Ali and Bernstein, Michael},
title = {Street-Level Algorithms: A Theory at the Gaps Between Policy and Decisions},
year = {2019},
isbn = {9781450359702},
publisher = {Association for Computing Machinery},
address = {New York, NY, USA},
url = {https://doi.org/10.1145/3290605.3300760},
doi = {10.1145/3290605.3300760},
booktitle = {Proceedings of the 2019 CHI Conference on Human Factors in Computing Systems},
pages = {1–13},
numpages = {13},
location = {Glasgow, Scotland Uk},
series = {CHI '19}
}

@inproceedings{Lin2012,
author = {Lin, Mu and Lane, Nicholas D. and Mohammod, Mashfiqui and Yang, Xiaochao and Lu, Hong and Cardone, Giuseppe and Ali, Shahid and Doryab, Afsaneh and Berke, Ethan and Campbell, Andrew T. and Choudhury, Tanzeem},
title = {BeWell+: multi-dimensional wellbeing monitoring with community-guided user feedback and energy optimization},
year = {2012},
isbn = {9781450317603},
publisher = {Association for Computing Machinery},
address = {New York, NY, USA},
url = {https://doi.org/10.1145/2448096.2448106},
doi = {10.1145/2448096.2448106},
booktitle = {Proceedings of the Conference on Wireless Health},
articleno = {10},
numpages = {8},
location = {San Diego, California},
series = {WH '12}
}

@inproceedings{Froehlich2009,
author = {Froehlich, Jon and Dillahunt, Tawanna and Klasnja, Predrag and Mankoff, Jennifer and Consolvo, Sunny and Harrison, Beverly and Landay, James A.},
title = {UbiGreen: investigating a mobile tool for tracking and supporting green transportation habits},
year = {2009},
isbn = {9781605582467},
publisher = {Association for Computing Machinery},
address = {New York, NY, USA},
url = {https://doi.org/10.1145/1518701.1518861},
doi = {10.1145/1518701.1518861},
booktitle = {Proceedings of the SIGCHI Conference on Human Factors in Computing Systems},
pages = {1043–1052},
numpages = {10},
location = {Boston, MA, USA},
series = {CHI '09}
}

@article{wang2022personalized,
  title={From Personalized Medicine to Population Health: A Survey of mHealth Sensing Techniques},
  author={Wang, Z. and others},
  journal={IEEE Internet of Things Journal},
  volume={9},
  number={17},
  pages={15413--15434},
  year={2022},
  publisher={IEEE},
  doi={10.1109/JIOT.2022.3161046}
}

@inproceedings{Cobbe2021,
author = {Cobbe, Jennifer and Lee, Michelle Seng Ah and Singh, Jatinder},
title = {Reviewable Automated Decision-Making: A Framework for Accountable Algorithmic Systems},
year = {2021},
isbn = {9781450383097},
publisher = {Association for Computing Machinery},
address = {New York, NY, USA},
url = {https://doi.org/10.1145/3442188.3445921},
doi = {10.1145/3442188.3445921},
booktitle = {Proceedings of the 2021 ACM Conference on Fairness, Accountability, and Transparency},
pages = {598–609},
numpages = {12},
location = {Virtual Event, Canada},
series = {FAccT '21}
}

@inproceedings{Zhang2020,
author = {Zhang, Yunfeng and Liao, Q. Vera and Bellamy, Rachel K. E.},
title = {Effect of confidence and explanation on accuracy and trust calibration in AI-assisted decision making},
year = {2020},
isbn = {9781450369367},
publisher = {Association for Computing Machinery},
address = {New York, NY, USA},
url = {https://doi.org/10.1145/3351095.3372852},
doi = {10.1145/3351095.3372852},
booktitle = {Proceedings of the 2020 Conference on Fairness, Accountability, and Transparency},
pages = {295–305},
numpages = {11},
location = {Barcelona, Spain},
series = {FAT* '20}
}

@article{ananny2018,
  title={Seeing without knowing: Limitations of the transparency ideal and its application to algorithmic accountability},
  author={Ananny, Mike and Crawford, Kate},
  journal={New Media \& Society},
  volume={20},
  number={3},
  pages={973--989},
  year={2018},
  publisher={SAGE Publications},
  doi={10.1177/1461444816676645}
}

@book{weick1995sensemaking,
  title={Sensemaking in Organizations},
  author={Weick, Karl E.},
  year={1995},
  publisher={Sage Publications},
  address={Thousand Oaks, CA}
}

@inproceedings{Kaur2022,
author = {Kaur, Harmanpreet and Adar, Eytan and Gilbert, Eric and Lampe, Cliff},
title = {Sensible AI: Re-imagining Interpretability and Explainability using Sensemaking Theory},
year = {2022},
isbn = {9781450393522},
publisher = {Association for Computing Machinery},
address = {New York, NY, USA},
url = {https://doi.org/10.1145/3531146.3533135},
doi = {10.1145/3531146.3533135},
booktitle = {Proceedings of the 2022 ACM Conference on Fairness, Accountability, and Transparency},
pages = {702–714},
numpages = {13},
location = {Seoul, Republic of Korea},
series = {FAccT '22}
}

@article{Pan2022,
author = {Pan, Christina A. and Yakhmi, Sahil and Iyer, Tara P. and Strasnick, Evan and Zhang, Amy X. and Bernstein, Michael S.},
title = {Comparing the Perceived Legitimacy of Content Moderation Processes: Contractors, Algorithms, Expert Panels, and Digital Juries},
year = {2022},
issue_date = {April 2022},
publisher = {Association for Computing Machinery},
address = {New York, NY, USA},
volume = {6},
number = {CSCW1},
url = {https://doi.org/10.1145/3512929},
doi = {10.1145/3512929},
journal = {Proc. ACM Hum.-Comput. Interact.},
month = apr,
articleno = {82},
numpages = {31}
}

@inproceedings{Jhaver2024,
author = {Jhaver, Shagun and Rathi, Himanshu and Saha, Koustuv},
title = {Bystanders of Online Moderation: Examining the Effects of Witnessing Post-Removal Explanations},
year = {2024},
isbn = {9798400703300},
publisher = {Association for Computing Machinery},
address = {New York, NY, USA},
url = {https://doi.org/10.1145/3613904.3642204},
doi = {10.1145/3613904.3642204},
booktitle = {Proceedings of the 2024 CHI Conference on Human Factors in Computing Systems},
articleno = {191},
numpages = {9},
location = {Honolulu, HI, USA},
series = {CHI '24}
}

@article{Grill2022,
author = {Grill, Gabriel and Andalibi, Nazanin},
title = {Attitudes and Folk Theories of Data Subjects on Transparency and Accuracy in Emotion Recognition},
year = {2022},
issue_date = {April 2022},
publisher = {Association for Computing Machinery},
address = {New York, NY, USA},
volume = {6},
number = {CSCW1},
url = {https://doi.org/10.1145/3512925},
doi = {10.1145/3512925},
journal = {Proc. ACM Hum.-Comput. Interact.},
month = apr,
articleno = {78},
numpages = {35}
}

@article{sherman2014one,
  author    = {Dawn Nafus and Jamie Sherman},
  title     = {This One Does Not Go Up to 11: The Quantified Self Movement as an Alternative Big Data Practice},
  journal   = {International Journal of Communication},
  volume    = {8},
  pages     = {1784--1794},
  year      = {2014},
  issn      = {1932-8036},
  url       = {https://ijoc.org/index.php/ijoc/article/view/2170/1157}
}

@book{lupton2016quantified,
  title={The quantified self},
  author={Lupton, Deborah},
  year={2016},
  publisher={John Wiley \& Sons}
}

@inproceedings{epstein2015lived,
  title={A lived informatics model of personal informatics},
  author={Epstein, Daniel A and Ping, An and Fogarty, James and Munson, Sean A},
  booktitle={Proceedings of the 2015 ACM international joint conference on pervasive and ubiquitous computing},
  pages={731--742},
  year={2015}
}

@inproceedings{choe2014understanding,
  title={Understanding quantified-selfers' practices in collecting and exploring personal data},
  author={Choe, Eun Kyoung and Lee, Nicole B and Lee, Bongshin and Pratt, Wanda and Kientz, Julie A},
  booktitle={Proceedings of the SIGCHI conference on human factors in computing systems},
  pages={1143--1152},
  year={2014}
}

@inproceedings{rooksby2014personal,
  title={Personal tracking as lived informatics},
  author={Rooksby, John and Rost, Mattias and Morrison, Alistair and Chalmers, Matthew},
  booktitle={Proceedings of the SIGCHI conference on human factors in computing systems},
  pages={1163--1172},
  year={2014}
}

@article{klasnja2015microrandomized,
  title={Microrandomized trials: An experimental design for developing just-in-time adaptive interventions.},
  author={Klasnja, Predrag and Hekler, Eric B and Shiffman, Saul and Boruvka, Audrey and Almirall, Daniel and Tewari, Ambuj and Murphy, Susan A},
  journal={Health psychology},
  volume={34},
  number={S},
  pages={1220},
  year={2015},
  publisher={American Psychological Association}
}

@article{veinot2018good,
  title={Good intentions are not enough: how informatics interventions can worsen inequality},
  author={Veinot, Tiffany C and Mitchell, Hannah and Ancker, Jessica S},
  journal={Journal of the American Medical Informatics Association},
  volume={25},
  number={8},
  pages={1080--1088},
  year={2018},
  publisher={Oxford University Press}
}

@inproceedings{cheng2019explaining,
  title={Explaining decision-making algorithms through UI: Strategies to help non-expert stakeholders},
  author={Cheng, Hao-Fei and Wang, Ruotong and Zhang, Zheng and O'connell, Fiona and Gray, Terrance and Harper, F Maxwell and Zhu, Haiyi},
  booktitle={Proceedings of the 2019 chi conference on human factors in computing systems},
  pages={1--12},
  year={2019}
}

@article{saxena2021framework,
  title={A framework of high-stakes algorithmic decision-making for the public sector developed through a case study of child-welfare},
  author={Saxena, Devansh and Badillo-Urquiola, Karla and Wisniewski, Pamela J and Guha, Shion},
  journal={Proceedings of the ACM on Human-Computer Interaction},
  volume={5},
  number={CSCW2},
  pages={1--41},
  year={2021},
  publisher={ACM New York, NY, USA}
}

@inproceedings{alkhatib2017examining,
  title={Examining crowd work and gig work through the historical lens of piecework},
  author={Alkhatib, Ali and Bernstein, Michael S and Levi, Margaret},
  booktitle={Proceedings of the 2017 CHI conference on human factors in computing systems},
  pages={4599--4616},
  year={2017}
}

@article{ma2021advertiser,
  title={"How advertiser-friendly is my video?": YouTuber's Socioeconomic Interactions with Algorithmic Content Moderation},
  author={Ma, Renkai and Kou, Yubo},
  journal={Proceedings of the ACM on human-computer interaction},
  volume={5},
  number={CSCW2},
  pages={1--25},
  year={2021},
  publisher={ACM New York, NY, USA}
}

@article{mohlmann2021algorithmic,
  title={Algorithmic management of work on online labor platforms: When matching meets control},
  author={M{\"o}hlmann, Mareike and Zalmanson, Lior and Henfridsson, Ola and Gregory, Robert Wayne},
  journal={MIS quarterly},
  volume={45},
  number={4},
  pages={1999--2022},
  year={2021},
  publisher={Management Information Systems Research Center, University of Minnesota}
}

@article{rosenblat2016algorithmic,
  title={Algorithmic labor and information asymmetries: A case study of Uber’s drivers},
  author={Rosenblat, Alex and Stark, Luke},
  journal={International journal of communication},
  volume={10},
  pages={3758--3784},
  year={2016}
}

@article{jarrahi2021algorithmic,
  title={Algorithmic management in a work context},
  author={Jarrahi, Mohammad Hossein and Newlands, Gemma and Lee, Min Kyung and Wolf, Christine T and Kinder, Eliscia and Sutherland, Will},
  journal={Big data \& society},
  volume={8},
  number={2},
  pages={20539517211020332},
  year={2021},
  publisher={SAGE Publications Sage UK: London, England}
}

@book{bowker2015boundary,
  title={Boundary objects and beyond: Working with Leigh Star},
  author={Bowker, Geoffrey C and Timmermans, Stefan and Clarke, Adele E and Balka, Ellen},
  year={2015},
  publisher={MIT press}
}

@article{star1999ethnography,
  title={The ethnography of infrastructure},
  author={Star, Susan Leigh},
  journal={American behavioral scientist},
  volume={43},
  number={3},
  pages={377--391},
  year={1999},
  publisher={Sage Publications, Inc.}
}

@inproceedings{pirolli2005sensemaking,
  title={The sensemaking process and leverage points for analyst technology as identified through cognitive task analysis},
  author={Pirolli, Peter and Card, Stuart},
  booktitle={Proceedings of international conference on intelligence analysis},
  volume={5},
  number={1},
  pages={2--4},
  year={2005},
  organization={McLean, VA, USA}
}

@article{braun2019reflecting,
  title={Reflecting on reflexive thematic analysis},
  author={Braun, Virginia and Clarke, Victoria},
  journal={Qualitative research in sport, exercise and health},
  volume={11},
  number={4},
  pages={589--597},
  year={2019},
  publisher={Taylor \& Francis}
}

@misc{braun2022thematic,
  title={Thematic Analysis: A Practical Guide, edited by A. Maher},
  author={Braun, Virginia and Clarke, Victoria},
  year={2022},
  publisher={Sage}
}

@inproceedings{Pavlov2026,
author = {Pavlov, Borislav and Li, Jiajin and Fang, Jun and Wang, Yuntao and Shi, Yuanchun},
title = {Routine Computing: A Systematic Review of Sensing Daily Life Dimensions Towards Human-Centered Goals},
year = {2026},
isbn = {9798400722783},
publisher = {Association for Computing Machinery},
address = {New York, NY, USA},
url = {https://doi.org/10.1145/3772318.3791269},
doi = {10.1145/3772318.3791269},
booktitle = {Proceedings of the 2026 CHI Conference on Human Factors in Computing Systems},
articleno = {68},
numpages = {21},
location = {
},
series = {CHI '26}
}

@article{weiser1999computer,
  title={The computer for the 21st century},
  author={Weiser, Mark},
  journal={ACM SIGMOBILE mobile computing and communications review},
  volume={3},
  number={3},
  pages={3--11},
  year={1999},
  publisher={ACM New York, NY, USA}
}

@article{abowd2000charting,
  title={Charting past, present, and future research in ubiquitous computing},
  author={Abowd, Gregory D and Mynatt, Elizabeth D},
  journal={ACM Transactions on Computer-Human Interaction (TOCHI)},
  volume={7},
  number={1},
  pages={29--58},
  year={2000},
  publisher={ACM New York, NY, USA}
}

@inproceedings{karimi2021algorithmic,
  title={Algorithmic recourse: from counterfactual explanations to interventions},
  author={Karimi, Amir-Hossein and Sch{\"o}lkopf, Bernhard and Valera, Isabel},
  booktitle={Proceedings of the 2021 ACM conference on fairness, accountability, and transparency},
  pages={353--362},
  year={2021}
}

@inproceedings{venkatasubramanian2020philosophical,
  title={The philosophical basis of algorithmic recourse},
  author={Venkatasubramanian, Suresh and Alfano, Mark},
  booktitle={Proceedings of the 2020 conference on fairness, accountability, and transparency},
  pages={284--293},
  year={2020}
}

@inproceedings{kaur2020interpreting,
  title={Interpreting interpretability: understanding data scientists' use of interpretability tools for machine learning},
  author={Kaur, Harmanpreet and Nori, Harsha and Jenkins, Samuel and Caruana, Rich and Wallach, Hanna and Wortman Vaughan, Jennifer},
  booktitle={Proceedings of the 2020 CHI conference on human factors in computing systems},
  pages={1--14},
  year={2020}
}

@inproceedings{hirsch2017designing,
  title={Designing contestability: Interaction design, machine learning, and mental health},
  author={Hirsch, Tad and Merced, Kritzia and Narayanan, Shrikanth and Imel, Zac E and Atkins, David C},
  booktitle={Proceedings of the 2017 conference on designing interactive systems},
  pages={95--99},
  year={2017}
}

@inproceedings{liao2020questioning,
  title={Questioning the AI: informing design practices for explainable AI user experiences},
  author={Liao, Q Vera and Gruen, Daniel and Miller, Sarah},
  booktitle={Proceedings of the 2020 CHI conference on human factors in computing systems},
  pages={1--15},
  year={2020}
}

@inproceedings{muller2016machine,
  title={Machine learning and grounded theory method: convergence, divergence, and combination},
  author={Muller, Michael and Guha, Shion and Baumer, Eric PS and Mimno, David and Shami, N Sadat},
  booktitle={Proceedings of the 2016 ACM international conference on supporting group Work},
  pages={3--8},
  year={2016}
}

@article{mcdonald2019reliability,
  title={Reliability and inter-rater reliability in qualitative research: Norms and guidelines for CSCW and HCI practice},
  author={McDonald, Nora and Schoenebeck, Sarita and Forte, Andrea},
  journal={Proceedings of the ACM on human-computer interaction},
  volume={3},
  number={CSCW},
  pages={1--23},
  year={2019},
  publisher={ACM New York, NY, USA}
}

@article{braun2006using,
  title={Using thematic analysis in psychology},
  author={Braun, Virginia and Clarke, Victoria},
  journal={Qualitative research in psychology},
  volume={3},
  number={2},
  pages={77--101},
  year={2006},
  publisher={Taylor \& Francis}
}

@incollection{irani2019justice,
  title={Justice for data janitors},
  author={Irani, Lilly},
  booktitle={Think in public: A Public Books reader},
  pages={23--40},
  year={2019},
  publisher={Columbia University Press}
}

@article{barocas2016big,
  title={Big data's disparate impact},
  author={Barocas, Solon and Selbst, Andrew D},
  journal={Calif. L. Rev.},
  volume={104},
  pages={671},
  year={2016},
  publisher={HeinOnline}
}

@book{costanza2020design,
  title={Design justice: Community-led practices to build the worlds we need},
  author={Costanza-Chock, Sasha},
  year={2020},
  publisher={The MIT Press}
}

@book{d2020data,
  title={Data feminism},
  author={D'ignazio, Catherine and Klein, Lauren F},
  volume={10},
  year={2020},
  publisher={MIT press Cambridge, MA}
}

@article{bovens2002street,
  title={From street-level to system-level bureaucracies: How information and communication technology is transforming administrative discretion and constitutional control},
  author={Bovens, Mark and Zouridis, Stavros},
  journal={Public administration review},
  volume={62},
  number={2},
  pages={174--184},
  year={2002},
  publisher={Wiley Online Library}
}

@inproceedings{passi2019problem,
  title={Problem formulation and fairness},
  author={Passi, Samir and Barocas, Solon},
  booktitle={Proceedings of the conference on fairness, accountability, and transparency},
  pages={39--48},
  year={2019}
}

@article{wang2019human,
  title={Human-AI collaboration in data science: Exploring data scientists' perceptions of automated AI},
  author={Wang, Dakuo and Weisz, Justin D and Muller, Michael and Ram, Parikshit and Geyer, Werner and Dugan, Casey and Tausczik, Yla and Samulowitz, Horst and Gray, Alexander},
  journal={Proceedings of the ACM on human-computer interaction},
  volume={3},
  number={CSCW},
  pages={1--24},
  year={2019},
  publisher={ACM New York, NY, USA}
}

@article{buccinca2021trust,
  title={To trust or to think: cognitive forcing functions can reduce overreliance on AI in AI-assisted decision-making},
  author={Bu{\c{c}}inca, Zana and Malaya, Maja Barbara and Gajos, Krzysztof Z},
  journal={Proceedings of the ACM on Human-computer Interaction},
  volume={5},
  number={CSCW1},
  pages={1--21},
  year={2021},
  publisher={ACM New York, NY, USA}
}

@inproceedings{amershi2019guidelines,
  title={Guidelines for human-AI interaction},
  author={Amershi, Saleema and Weld, Dan and Vorvoreanu, Mihaela and Fourney, Adam and Nushi, Besmira and Collisson, Penny and Suh, Jina and Iqbal, Shamsi and Bennett, Paul N and Inkpen, Kori and others},
  booktitle={Proceedings of the 2019 chi conference on human factors in computing systems},
  pages={1--13},
  year={2019}
}

@inproceedings{kang2024app,
  title={``This App Said I Had Severe Depression, and Now I Don't Know What to Do'': The Unintentional Harms of Mental Health Applications},
  author={Kang, Rachael M and Reynolds, Tera L},
  booktitle={Proceedings of the 2024 CHI conference on human factors in computing systems},
  pages={1--17},
  year={2024}
}

@inproceedings{jhaver2018algorithmic,
  title={Algorithmic anxiety and coping strategies of Airbnb hosts},
  author={Jhaver, Shagun and Karpfen, Yoni and Antin, Judd},
  booktitle={Proceedings of the 2018 CHI conference on human factors in computing systems},
  pages={1--12},
  year={2018}
}

@article{siles2020folk,
  title={Folk theories of algorithmic recommendations on Spotify: Enacting data assemblages in the global South},
  author={Siles, Ignacio and Segura-Castillo, Andr{\'e}s and Sol{\'\i}s, Ricardo and Sancho, M{\'o}nica},
  journal={Big Data \& Society},
  volume={7},
  number={1},
  pages={2053951720923377},
  year={2020},
  publisher={SAGE Publications Sage UK: London, England}
}

@article{bucher2017algorithmic,
  title={The algorithmic imaginary: Exploring the ordinary affects of Facebook algorithms},
  author={Bucher, Taina},
  journal={Information, communication \& society},
  volume={20},
  number={1},
  pages={30--44},
  year={2017},
  publisher={Taylor \& Francis}
}

@article{ytre2021folk,
  title={Folk theories of algorithms: Understanding digital irritation},
  author={Ytre-Arne, Brita and Moe, Hallvard},
  journal={Media, Culture \& Society},
  volume={43},
  number={5},
  pages={807--824},
  year={2021},
  publisher={Sage Publications Sage UK: London, England}
}

@article{belur2020systematic,
  title={A systematic review of the effectiveness of the electronic monitoring of offenders},
  author={Belur, Jyoti and Thornton, Amy and Tompson, Lisa and Manning, Matthew and Sidebottom, Aiden and Bowers, Kate},
  journal={Journal of Criminal Justice},
  volume={68},
  pages={101686},
  year={2020},
  publisher={Elsevier}
}

@inproceedings{he2025myo,
  title={Myo-Trainer: A Vision-based Muscle-Aware Motion Feedback System for In-Home Resistance Training},
  author={He, Yuting and Wang, Xinyan and Yuan, Mu and Yang, Bufang and Jiang, Siyang and Huang, Yihua and Yu, Doris SF and Xing, Guoliang and Chen, Hongkai},
  booktitle={Proceedings of the 31st Annual International Conference on Mobile Computing and Networking},
  pages={742--757},
  year={2025}
}

@book{eubanks2017automating,
  author    = {Virginia Eubanks},
  title     = {Automating Inequality: How High-Tech Tools Profile, Police, and Punish the Poor},
  publisher = {St. Martin's Press},
  address   = {New York, NY},
  year      = {2017},
  isbn      = {9781250074317}
}

@article{guo2024vivar,
  title={Vivar: A generative AR system for intuitive multi-modal sensor data presentation},
  author={Guo, Yunqi and Hou, Kaiyuan and Fu, Heming and Chen, Hongkai and Yan, Zhenyu and Xing, Guoliang and Jiang, Xiaofan},
  journal={arXiv preprint arXiv:2412.13509},
  year={2024}
}

@inproceedings{choksi2024sensemo,
  title={SensEmo: Enabling affective learning through real-time emotion recognition with smartwatches},
  author={Choksi, Kushan and Chen, Hongkai and Joshi, Karan and Jade, Sukrutha and Nirjon, Shahriar and Lin, Shan},
  booktitle={2024 IEEE 21st International Conference on Mobile Ad-Hoc and Smart Systems (MASS)},
  pages={453--459},
  year={2024},
  organization={IEEE}
}

@inproceedings{huang2019magtrack,
  title={Magtrack: Enabling safe driving monitoring with wearable magnetics},
  author={Huang, Hua and Chen, Hongkai and Lin, Shan},
  booktitle={Proceedings of the 17th annual international conference on mobile systems, applications, and services},
  pages={326--339},
  year={2019}
}

@article{lane2010survey,
  title={A survey of mobile phone sensing},
  author={Lane, Nicholas D and Miluzzo, Emiliano and Lu, Hong and Peebles, Daniel and Choudhury, Tanzeem and Campbell, Andrew T},
  journal={IEEE Communications magazine},
  volume={48},
  number={9},
  pages={140--150},
  year={2010},
  publisher={IEEE}
}

@inproceedings{ma2023ensemble,
  title={An ensemble learning approach for exercise detection in patients with type 1 diabetes},
  author={Ma, Ke and Chen, Hongkai and Lin, Shan},
  booktitle={Proceedings of the 2023 7th International Conference on Big Data and Internet of Things},
  pages={70--75},
  year={2023}
}

@article{hightower2002location,
  title={Location systems for ubiquitous computing},
  author={Hightower, Jeffrey and Borriello, Gaetano},
  journal={computer},
  volume={34},
  number={8},
  pages={57--66},
  year={2002},
  publisher={IEEE}
}

@article{nahum2016just,
  title={Just-in-time adaptive interventions (JITAIs) in mobile health: key components and design principles for ongoing health behavior support},
  author={Nahum-Shani, Inbal and Smith, Shawna N and Spring, Bonnie J and Collins, Linda M and Witkiewitz, Katie and Tewari, Ambuj and Murphy, Susan A},
  journal={Annals of behavioral medicine},
  pages={1--17},
  year={2016},
  publisher={Springer}
}

@inproceedings{rader2018explanations,
  title={Explanations as mechanisms for supporting algorithmic transparency},
  author={Rader, Emilee and Cotter, Kelley and Cho, Janghee},
  booktitle={Proceedings of the 2018 CHI conference on human factors in computing systems},
  pages={1--13},
  year={2018}
}

@inproceedings{kizilcec2016much,
  title={How much information? Effects of transparency on trust in an algorithmic interface},
  author={Kizilcec, Ren{\'e} F},
  booktitle={Proceedings of the 2016 CHI conference on human factors in computing systems},
  pages={2390--2395},
  year={2016}
}

@article{dietvorst2015algorithm,
  title={Algorithm aversion: people erroneously avoid algorithms after seeing them err.},
  author={Dietvorst, Berkeley J and Simmons, Joseph P and Massey, Cade},
  journal={Journal of experimental psychology: General},
  volume={144},
  number={1},
  pages={114},
  year={2015},
  publisher={American Psychological Association}
}

@inproceedings{bansal2021does,
  title={Does the whole exceed its parts? the effect of ai explanations on complementary team performance},
  author={Bansal, Gagan and Wu, Tongshuang and Zhou, Joyce and Fok, Raymond and Nushi, Besmira and Kamar, Ece and Ribeiro, Marco Tulio and Weld, Daniel},
  booktitle={Proceedings of the 2021 CHI conference on human factors in computing systems},
  pages={1--16},
  year={2021}
}

@article{nellis2014understanding,
  title={Understanding the electronic monitoring of offenders in Europe: Expansion, regulation and prospects},
  author={Nellis, Mike},
  journal={Crime, Law and Social Change},
  volume={62},
  number={4},
  pages={489--510},
  year={2014},
  publisher={Springer}
}

@article{arakawa2023prism,
  title={Prism-tracker: A framework for multimodal procedure tracking using wearable sensors and state transition information with user-driven handling of errors and uncertainty},
  author={Arakawa, Riku and Yakura, Hiromu and Mollyn, Vimal and Nie, Suzanne and Russell, Emma and DeMeo, Dustin P and Reddy, Haarika A and Maytin, Alexander K and Carroll, Bryan T and Lehman, Jill Fain and others},
  journal={Proceedings of the ACM on Interactive, Mobile, Wearable and Ubiquitous Technologies},
  volume={6},
  number={4},
  pages={1--27},
  year={2023},
  publisher={ACM New York, NY, USA}
}

@article{li2025vital,
  title={Vital Insight: Assisting Experts' Context-Driven Sensemaking of Multi-modal Personal Tracking Data Using Visualization and Human-in-the-Loop LLM},
  author={Li, Jiachen and Li, Xiwen and Steinberg, Justin and Choube, Akshat and Yao, Bingsheng and Xu, Xuhai and Wang, Dakuo and Mynatt, Elizabeth and Mishra, Varun},
  journal={Proceedings of the ACM on Interactive, Mobile, Wearable and Ubiquitous Technologies},
  volume={9},
  number={3},
  pages={1--37},
  year={2025},
  publisher={ACM, New York, NY, USA},
  doi ={10.1145/3749508}
}

\newpage
\appendix 
\section{Participant Demographics and Interview Guides}

\begin{table}[h]
\caption{Participant Demographics. MI: Monitored individual. SO: Supervising officer. U/R: Urban/Rural. }
\label{tab:participants}
\small
\begin{tabularx}{\textwidth}{@{} c c >{\raggedright\arraybackslash}X >{\raggedright\arraybackslash}X c c c c @{}}
\toprule
ID & Identity & Wearable Computing Systems & Occupation & Education & Age & Gender & U/R \\
\midrule
1 & MI & GPS ankle monitor & Office Clerk & Bachelor’s Degree & 28 & M & R \\
2 & MI & GPS ankle monitor + mobile phone & Courier & High School & 32 & F & R \\
3 & MI & GPS ankle monitor & Construction Worker & Middle School & 35 & F & U \\
4 & MI & GPS ankle monitor + wrist alcohol sensor & Chef & High School & 55 & M & U \\
5 & MI & GPS ankle monitor & Unemployed & High School & 29 & F & R \\
6 & MI & GPS ankle monitor & Package Courier & High School & 34 & M & R \\
7 & MI & Smart wristband & None & High School & 26 & F & U \\
8 & MI & GPS ankle monitor & Office Staff & College Degree & 33 & M & U \\
9 & MI & GPS ankle monitor & Street Vendor & Middle School & 30 & M & U \\
10 & MI & GPS ankle monitor + mobile phone & Unemployed & High School & 36 & M & R \\
11 & MI & GPS ankle monitor & College Student & High School & 27 & M & U \\
12 & MI & GPS ankle monitor + mobile phone & Office Clerk & College Degree & 31 & M & R \\
13 & MI & GPS ankle monitor & Factory Worker & Middle School & 37 & F & R \\
14 & MI & GPS ankle monitor & Retail Worker & High School & 33 & F & R \\
15 & MI & Smart wristband & Kitchen Worker & High School & 27 & M & U \\
16 & MI & GPS ankle monitor & Company Employee & Bachelor’s Degree & 45 & M & R \\
17 & MI & GPS ankle monitor + smart wristband + mobile phone & Ride-hailing Driver & High School & 29 & M & U \\
18 & MI & GPS ankle monitor & Unemployed & Middle School & 44 & F & U \\
19 & MI & GPS ankle monitor & Construction Worker & Middle School & 35 & M & U \\
20 & MI & GPS ankle monitor & Delivery Rider & High School & 30 & M & R \\
21 & MI & GPS ankle monitor + physiological sensor & Unemployed & High School & 32 & M & R \\
22 & MI & Smart wristband & Banquet Worker & High School & 31 & M & R \\
23 & MI & GPS ankle monitor & Informal Worker & Middle School & 34 & M & R \\
24 & MI & GPS ankle monitor & Office Staff & College Degree & 34 & F & U \\
25 & MI & GPS ankle monitor & Editor & High School & 27 & M & U \\
26 & MI & Smart wristband & Labor Worker & Middle School & 35 & F & U \\
27 & SO & None & Community Correction Officer & Bachelor's Degree & 41 & M & U \\
28 & SO & None & Parole Officer & Bachelor's Degree & 38 & F & U \\
29 & SO & None & Police Officer & Bachelor's Degree & 45 & M & R \\
30 & SO & None & Law Enforcement Officer & Bachelor's Degree & 36 & M & U \\
31 & SO & None & Law Enforcement Officer & Bachelor's Degree & 42 & M & R \\
32 & SO & None & Law Enforcement Officer & Master's Degree & 39 & F & U \\
33 & SO & None & Parole Officer & Bachelor's Degree & 44 & M & R \\
34 & SO & None & Parole Officer & Bachelor's Degree & 37 & M & R \\
35 & SO & None & Law Enforcement Officer & Master's Degree & 46 & M & U \\
36 & SO & None & Parole Officer & Bachelor's Degree & 40 & F & R \\
37 & SO & None & Community Correction Officer & Bachelor's Degree & 35 & M & U \\
38 & SO & None & Parole Officer & Bachelor's Degree & 43 & M & R \\
\bottomrule
\end{tabularx}
\end{table}

\begin{table*}[t]
\caption{Interview Guide for Monitored Individuals}
\label{tab:interview_supervised}
\small
\renewcommand{\arraystretch}{1.3}
\begin{tabularx}{\textwidth}{@{} >{\raggedright\arraybackslash}p{3.5cm} >{\raggedright\arraybackslash}X >{\raggedright\arraybackslash}X @{}}
\toprule
\textbf{Construct} & \textbf{Core Question} & \textbf{Probes} \\
\midrule
Daily Constraints Experience & Can you describe the requirements or restrictions you currently need to follow? & How do these requirements appear in your daily life? Are there situations that feel easy or difficult to manage? \\
Organization of Activities & How do you usually organize your daily activities under these requirements? & Are there situations where you adjust your behavior? Can you give an example? \\
System Understanding & How do you think the system records or evaluates your status (e.g., location, time, behavior)? & How did you form this understanding? Has it changed over time? \\
Experiences with System Records & Can you describe any experiences you’ve had with how the system records your activities? & How did you interpret those situations? Did they influence what you did afterward? \\
Clarity of Rules & When following these requirements, how clear or unclear do things feel to you? & Are there situations where you feel more certain or less certain? \\
Handling Unclear Situations & When you are unsure about how something might be recorded or evaluated, what do you usually do? & Do you tend to act differently in such situations? Can you give an example? \\
Behavioral Changes Over Time & Over time, have there been any changes in how you behave under the system? & What led to these changes? Are there situations where your behavior stayed the same? \\
Decision-Making Considerations & When making everyday decisions, what factors do you usually consider? & Do system-related considerations play a role? Can you give an example? \\
Risk Perception & How do you think about the possibility of something going wrong or being flagged? & Are there situations you consider more or less risky? Why? \\
Coping Strategies & When you are not fully certain about the rules or outcomes, how do you usually respond? & Do you tend to be more cautious, flexible, or something else? \\
Understanding of Supervising Officers & How do you think supervising officers interpret or use the data collected by the system? & Do you feel you understand their decision-making? Why or why not? \\
Differences in Interpretation & In your experience, how aligned or different are your understandings compared to supervising officers? & Can you recall a situation where there was agreement or disagreement? \\
Emotional Experience & How would you describe your overall experience of living with the system? & Are there moments that feel stressful, neutral, or positive? \\
Attitudes and Behavioral Impact & Has your experience influenced how you think about the system or rules? & Has it affected how you behave in everyday life? \\
\bottomrule
\end{tabularx}
\end{table*}

\begin{table*}[t]
\caption{Interview Guide for Supervising Officers}
\label{tab:interview_authorities}
\small
\renewcommand{\arraystretch}{1.3}
\begin{tabularx}{\textwidth}{@{} >{\raggedright\arraybackslash}p{3.5cm} >{\raggedright\arraybackslash}X >{\raggedright\arraybackslash}X @{}}
\toprule
\textbf{Construct} & \textbf{Core Question} & \textbf{Probes} \\
\midrule
Work Process & Can you describe how you typically use the system in your daily work? & What kinds of information do you usually focus on? \\
Data Presentation & How is information presented to you in the system? & Which types of data are most important for your work? \\
Data Interpretation & When you encounter a record or alert, how do you usually make sense of it? & What kinds of information or context do you consider? \\
Development of Interpretation & Over time, have you developed ways of interpreting system data? & How did these approaches develop? \\
Behavior Inference & How do you infer a person’s behavior based on the available data? & Are there certain patterns that draw your attention? \\
Handling Ambiguous Data & Are there situations where the data is difficult to interpret? & How do you usually deal with such situations? \\
Decision-Making Process & When the data does not clearly indicate what happened, how do you make decisions? & Do you wait, seek more information, or act immediately? \\
Intervention Conditions & In what situations are you more likely to take action? & When might you choose not to act? \\
Individual Differences & Do you take into account your knowledge of specific individuals when interpreting data? & Can you give an example? \\
Pattern Recognition & How do repeated patterns of behavior influence your judgment? & Are repeated events treated differently from single events? \\
Risk Consideration & How do you think about the risks of making incorrect decisions versus missing potential issues? & How do you balance these considerations? \\
Interaction with Monitored Individuals & Have you encountered situations where individuals questioned or challenged the data? & How did you handle those situations? \\
Perception of User Understanding & How do you think monitored individuals understand the system? & Does their understanding affect their behavior? \\
System Reflection & What aspects of the system do you find effective or challenging? & Are there situations that are difficult to handle? \\
Experience of Uncertainty & In your work, are there situations where uncertainty is present? & Where does this uncertainty typically come from? \\
\bottomrule
\end{tabularx}
\end{table*}

\end{document}